\documentclass[
    aps,
    pra,
    superscriptaddress,
    graphicx,
    amsmath,
    amssymb,
    reprint,
    floatfix,
    ]{revtex4-2}

\usepackage{graphicx} 
\usepackage{physics}

\usepackage{qcircuit}
\usepackage[dvipsnames]{xcolor}
\usepackage[normalem]{ulem}
\usepackage{verbatim}
\usepackage{braket}
\usepackage{orcidlink}  

\newcommand{\Vikas}[1]{{\textcolor{purple}{#1}}}

\newcommand{\ca}{$^{40}\textrm{Ca}^+~$}

\def \addCQuIC {Center for Quantum Information and Control, University of New Mexico, Albuquerque, 87131, NM, USA}

\def \addPandAUNM {Department of Physics and Astronomy, University of New Mexico, Albuquerque, NM, 87106, USA}
\begin{document}

\setlength{\abovecaptionskip}{5pt plus 2pt minus 2pt}
\setlength{\textfloatsep}{5pt plus 2pt minus 2pt}

\title{Single-ion logical qubit with strongly biased errors}

\author{Jameson O'Reilly}
\email{joreilly@uoregon.edu}
\affiliation{Department of Physics and Astronomy, University of Oregon, Eugene, OR, 97403, USA} 

\author{Vikas Buchemmavari}
\altaffiliation{Present address: Atom Computing, Berkeley, CA}
\affiliation{\addCQuIC} \affiliation{\addPandAUNM}

\author{Oliver Miller}
\affiliation{Department of Physics and Astronomy, University of Oregon, Eugene, OR, 97403, USA}

\author{Ivan H. Deutsch}
\affiliation{\addCQuIC} \affiliation{\addPandAUNM}

\author{David J. Wineland}
\affiliation{Department of Physics and Astronomy, University of Oregon, Eugene, OR, 97403, USA}

\author{David T. C. Allcock}
\affiliation{Department of Physics and Astronomy, University of Oregon, Eugene, OR, 97403, USA}

\begin{abstract}
Encoding logical qubits in high-dimensional qudits provides a mechanism to reduce the resources needed to achieve fault-tolerant error correction. Here, we study the error structure of a $Z$-basis spin-cat~\cite{omanakuttan2024faulttolerant} encoded in the metastable D$_{5/2}$ manifold of a $^{40}$Ca$^+$ ion. During a bias-preserving maximally-entangling gate, we project a maximum erasure fraction of $>96\%$, a bias of $\sim1000$ for those erasure errors to originate from the $\ket{\downarrow}\equiv\ket{D_{5/2},m_J=-5/2}$, and a strong Pauli error bias towards phase flips. Leakage and bit flip errors are negligible due to the simple level structure and selection rules, respectively. Further, we experimentally demonstrate repeated autonomous correction of amplitude errors induced by spontaneous scattering and by single qubit gates, which helps to prevent bit flips across long circuits. The simultaneous presence of all three of these error biases is unique to this encoding and this platform, which maintains its pre-existing compatibility with high-rate error correction codes and potential for ultra high-fidelity control. All of these features are known to enable more efficient quantum error correction on their own and their combination may lead to further gains.
\end{abstract}


\maketitle

\section{Introduction}\label{sec.motivation}
Quantum computation holds great promise for scientific and industrial applications, but achieving any practical utility will require fault-tolerant quantum error correction (QEC) to prevent the build-up of errors from imperfect operations~\cite{gottesman1997stabilizer,preskill1998fault}.
In the standard approaches, each subsystem encodes a two-level `physical' qubit, and the redundancy required for error correction comes from encoding `logical' qubits in large entangled states of many physical qubits~\cite{Shor1995,Steane1996,Kitaev1997}. Logical operations, syndrome diagnosis, and adaptive correction then require the use of many qubits, entangling operations, and state measurements, which add significant space and time overheads to any given circuit~\cite{Reiher2017,Gidney2025}. Minimizing these overheads through high-fidelity gates, judicious design of QEC codes, qubit error structures, and co-design for novel encodings will thus maximize the utility of a quantum computer with a given size.

One strategy is to build some of the redundancy directly into hardware by using extra energy levels that the qubit paradigm tries to discard. A subsystem with $d>2$ accessible levels, a qu\textit{d}it, has a large enough Hilbert space to host a protected code space on its own, so logical information can be encoded in fewer, down to single, subsystems~\cite{Gross_PRL_2021_spin_code_QEC}.
Bosonic degrees of freedom like the phonons of motion of trapped ions and the photon occupancy of superconducting microwave cavities have, in principle, infinite-dimensional Hilbert spaces although in practice these are truncated based on decoherence and finite energy considerations. They have hosted logical qubits (and in one case logical qudits~\cite{Brock2025}) including Gottesman–Kitaev–Preskill (GKP) states~\cite{Flhmann2019,CampagneIbarcq2020} and cat qubits~\cite{Rglade2024,Putterman2025}. 
However, these systems are not compatible with qubit shuttling and high-fidelity entangling gates between them are an ongoing experimental challenge~\cite{Matsos2025}. 
Another option is to encode information in large spin manifolds of trapped ions, neutral atoms, or impurities in solids~\cite{Gross_PRL_2021_spin_code_QEC,Lim2023,omanakuttan2024faulttolerant,jain2024absorption}. These codes can partially or fully correct errors, depending on the size of the spin and the code design, while maintaining the all-to-all connectivity of trapped atomic qubit platforms, which enables the use of high-rate quantum low-density parity-check (qLDPC) codes~\cite{gottesman2014fault,Bravyi2024,Xu2024}.

The overhead per logical qubit can be decreased further by employing measurement-free, sometimes called `autonomous,' QEC techniques that bypass noisy data-ancilla entangling gates and slow mid-circuit measurements.
In this approach, entropy is removed from the system via dissipation rather than the usual cycle of syndrome measurement and prescribed corrections~\cite{Sarovar2005,Reiter2017,Butt2025}. In the case of trapped ions, error-induced entropy can be transferred to the quantized motional modes~\cite{DeBry2026} and repeatedly removed by sympathetically cooling~\cite{Larson1986,Chen2017} with an ancilla ion~\cite{Li2026}. Similar protocols with the qubit and bosonic roles reversed have been used to stabilize bosonic encodings in superconducting cavities coupled to transmon ancilla qubits~\cite{Gertler2021,LachanceQuirion2024}.

A major limitation of single-subsystem encodings is that their code distance is limited by the available Hilbert space and thus cannot be arbitrarily scaled up to hit a target logical error rate. Unless their performance improves by many orders of magnitude, this implies that another, multi-spin QEC code will need to be concatenated on top of the autonomous layer~\cite{omanakuttan2024faulttolerant}. Our goal is then to minimize the overhead of this outer code by properly shaping the residual error structure of each single-element logical qubit.

For instance, errors with known time and location in a circuit, commonly referred to as `erasure' errors~\cite{grassl1997codes}, are much easier to correct than unidentified errors. QEC codes can generically correct twice as many erasure errors as Pauli errors and have much higher threshold probabilities when errors are predominantly erasure~\cite{Stace2009,Barrett2010,Wu_Puri_Thompson_2022_Nature_erasure,kang2023quantum,pecorari2025quantum}. Entangling operations with high erasure fractions have been demonstrated between neutral atom~\cite{ma2023high,Evered2023,Scholl2023}, superconducting~\cite{Mehta2026}, and trapped ion~\cite{quinn2026high} qubits. Efficient correction of erasure errors has also been demonstrated in a small array of neutral atoms~\cite{Zhang2026} although the larger-scale benefits of the erasure bias in this platform may be limited by the difficulty of non-destructively detecting all leakage from Rydberg levels~\cite{Pavlovich2026}. The benefits of erasure detection are expected to be even greater when there is a strong bias in terms of which logical qubit state is erased~\cite{sahay2023high}. This has been demonstrated for neutral ytterbium atoms with a bias of 15(9) during a maximally entangling gate~\cite{ma2023high}.

Finally, it can be beneficial to have a bias in the probability of different Pauli errors, typically phase flips being more likely than bit flips~\cite{Aliferis_biasCZ}. Errors with such a bias can be corrected using QEC codes with high encoding rate and thresholds such as thin rectangular surface~\cite{tuckett2018,BonillaAtaides2021} or repetition codes~\cite{Putterman2025}. These benefits have motivated the engineering of systems with a strong Pauli bias, specifically bosonic cat qubits in superconducting cavities~\cite{Puri_cat_PRX_2019_Girvin,Puri2020,Rglade2024}, spin cat qubits in neutral atoms~\cite{omanakuttan2024faulttolerant}, and dual-rail superconducting cavity qubits~\cite{Teoh2023,Mehta2026} where the Pauli bias is in the residual errors left over after erasure detection. It has also been noted in literature that trapped ions~\cite{Seis2023,Butt2025} and other spin systems~\cite{vanRiggelen2022,Cong_Lukin_QEC_Rydberg_PRX_2022} have a natural bias towards phase errors although that argument is based on long idling and transport times and is not necessarily true during logic operations~\cite{ballance2016,Gaebler2016}.

In the work reported here, we present a logical qubit encoding in a single trapped ion with the potential to leverage all of these QEC overhead reduction strategies simultaneously. The encoding has a high erasure fraction of $>96\%$ with $>99\%$ of erasures coming from one qubit state, which we confirm experimentally by studying spontaneous emission errors, and the probability of logical bit-flip errors is vanishingly small even without engineered dissipation~\cite{omanakuttan2024faulttolerant,Kruckenhauser2025}. These biases hold when entangling two such qubits using the $ZZ$ interaction presented in Ref.~\cite{quinn2026high}, which can be used to build a bias-preserving, universal logical gateset~\cite{Aliferis_biasCZ,Mehta2026,vuillot2026quantumnondemolitionmeasurementspractical}. Furthermore, contrary to recent demonstrations of single-ion logical qubits~\cite{DeBry2026,Li2026}, we utilize measurement-free error correction to enhance the Pauli bias rather than suppress it. We apply it to both spontaneous Raman scattering errors and single-qubit miscalibration errors. Finally, we note that this favorable error structure was achieved without sacrificing any of the existing benefits of trapped ion systems for low-overhead fault-tolerant quantum computing, namely their potential for all-to-all connectivity and ultra high-fidelity control. Altogether, these considerations point to an architecture that can greatly enhance the computational power of processors with limited qubit number.

In Section~\ref{sec:encoding}, we describe our logical qubit encoding and the physical limits to each of its biases. In Section~\ref{sec:protocol}, we introduce an autonomous error correction scheme for converting leakage into dephasing errors and correcting single-qubit miscalibration errors. Experimental results are presented in Section~\ref{sec:results} and in Section~\ref{sec:outlook} we provide an outlook on scaling this architecture and maximizing its potential for highly efficient logical quantum computing.


\begin{figure*}[t]
    \centering
    \includegraphics[width=0.9\linewidth]{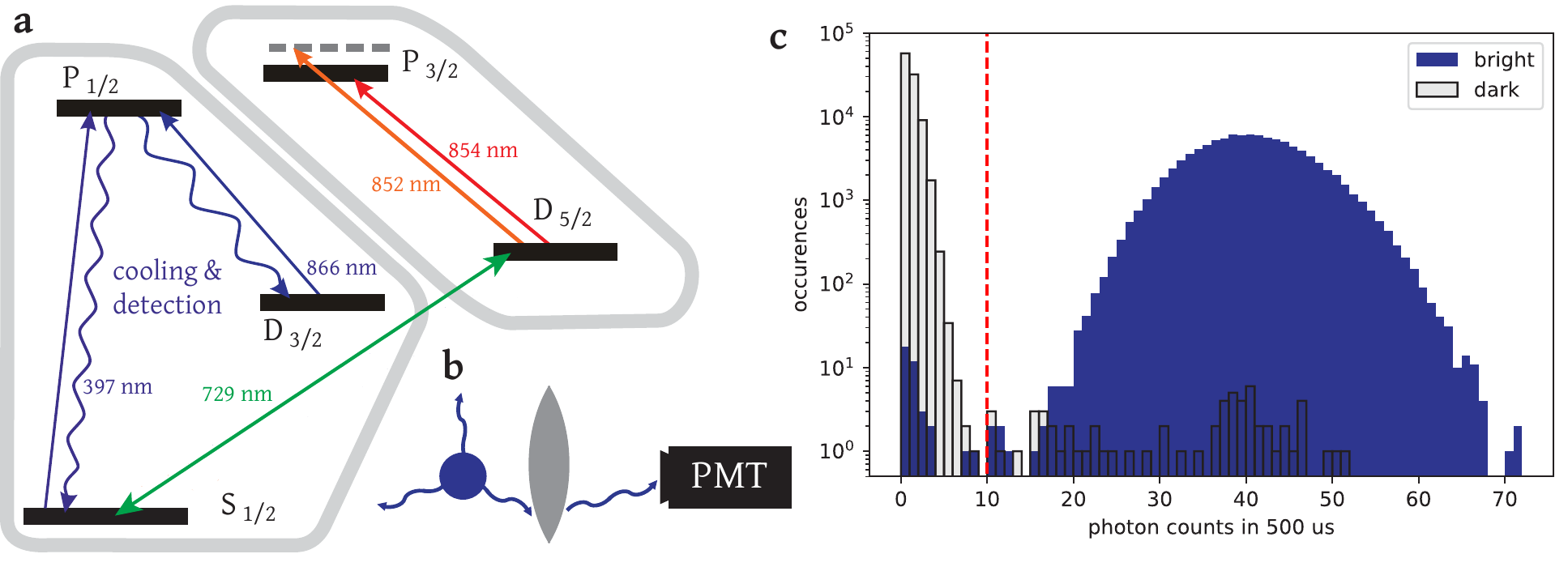}
    \caption{\textbf{Fluorescence checks for erasure conversion and readout.} (a) Truncated energy level diagram of \ca divided into the closed ``cooling \& detection" fluorescence system and the dark metastable $D_{5/2}$ qubit manifold plus the excited $P_{3/2}$ manifold that mediates stimulated Raman qubit transitions. The narrow 729\,nm transition can be driven to coherently bridge the two. (b) Fluorescence is collected via an NA 0.4 objective onto a photo-multiplier tube (PMT). (c) Histogram of PMT counts during a 500\,\textmu s fluorescence check for $D_{5/2}$ (`dark') and $S_{1/2}$ (`bright') preparation. The red, dashed vertical line at 10 counts represents the threshold for leakage and state detection.}
    \label{fig:erasureHisto}
\end{figure*}

\section{Encoding Overview}
\label{sec:encoding}

We define a $Z$-basis spin-5/2 cat qubit~\cite{omanakuttan2024faulttolerant} in the metastable $D_{5/2}$ manifold (lifetime 1.168(7)\,s~\cite{Barton2000}) of a trapped $^{40}\textrm{Ca}^+$ ion as
\begin{equation}
\begin{aligned}
&\ket{0}_L \equiv \ket{\uparrow}_{5/2}\equiv\ket{D_{5/2},m_J=+5/2},\\
&\ket{1}_L \equiv \ket{\downarrow}_{5/2}\equiv\ket{D_{5/2},m_J=-5/2}.
\end{aligned}
\end{equation}
Encoding in this manifold, which is spectrally isolated from the $S_{1/2}\leftrightarrow P_{1/2}\leftrightarrow D_{3/2}$ lambda system that is used for laser cooling and fluorescence-based state readout, enables mid-circuit sympathetic cooling via a second, co-trapped $^{40}\textrm{Ca}^+$ ion~\cite{yang2022realizing,shi2025long,Brudney2026} (see Sec.~\ref{sec:protocol}) as well as overhead-free erasure conversion of leakage to the ground $S_{1/2}$ and metastable $D_{3/2}$ manifolds. 

\subsection{Erasure conversion}
All natural $D_{5/2}$ decay events populate the $S_{1/2}$ or $D_{3/2}$ manifolds, which we detect by applying resonant 397\,nm and 866\,nm laser beams (see Fig.~\ref{fig:erasureHisto}(a)) for 500\,\textmu s in single-ion experiments and 1\,ms in two-ion experiments, a process we refer to as a fluorescence check (FC). Scattered 397\,nm photons are collected onto a photo-multiplier tube (PMT) by an imaging system with a numerical aperture (NA) of approximately 0.4 and we perform threshold detection to distinguish between 0, 1, and 2 bright ions in each FC. 

In the single-ion case (see Fig.~\ref{fig:erasureHisto}(c)), we set a threshold of $\geq10$ photons and find dark and bright measurement fidelities of $0.99936(8)$ and $0.99963(6)$, respectively. We discuss limits to these fidelities and more detailed performance characterization in Appendix~\ref{sec:erasure}. Our false-positive and false-negative erasure check probabilities are competitive with the best demonstrations in dual-rail superconducting~\cite{koottandavida2024erasure,levine2024demonstrating,hung2026fast} and neutral atom~\cite{ma2023high} systems, which is important for fully harnessing the logical-level benefits of erasure bias~\cite{chang2025surface,Gu2025}. Notably, this is achieved using the same hardware and beam parameters as for state readout, which is already an essential primitive of every atom-based quantum computer, sensor, and simulator. The mid-circuit check-induced error is currently much higher because our FC duration is comparable to the spin-5/2 coherence time of $T^*_2=131(2)$\,\textmu s, but this can be reduced in future work to $<10^{-4}$ by installing magnetic shielding~\cite{coherenceImprovement} or using nuclear spin manifolds~\cite{yang2025minute,gilbreth2026yttrium} and using a high-NA objective to enable 10\,\textmu s FCs~\cite{myerson2008high,crain2019high}.

\begin{figure}[t]
    \centering
    \includegraphics[width=0.9\linewidth]{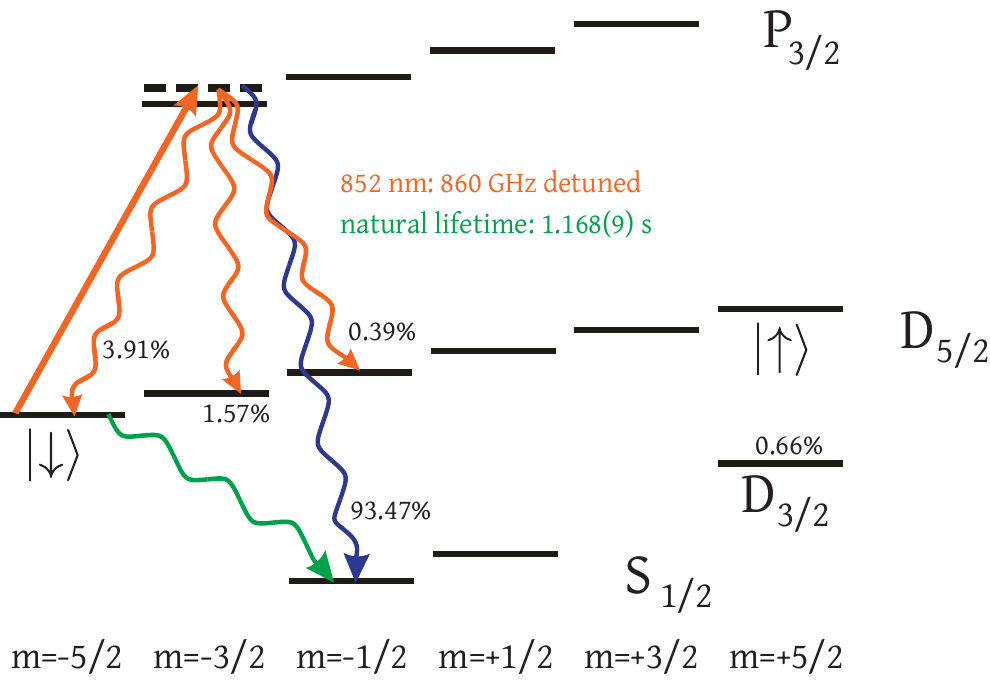}
    \caption{\textbf{Spontaneous photon scatter branching ratios.} Energy level diagram with Zeeman structure and optical transitions not to scale. Branching ratios come from Clebsch-Gordan coefficients and measurements in Ref.~\cite{gerritsma2008precision}. The metastable $D_{5/2}$ lifetime is taken from Ref.~\cite{Barton2000}. The spin-5/2 cat qubit states are labeled $\ket{\downarrow}$ and $\ket{\uparrow}$.}
    \label{fig:branching_ratios}
\end{figure}

\begin{figure*}[t]
    \centering
    \includegraphics[width=\linewidth]{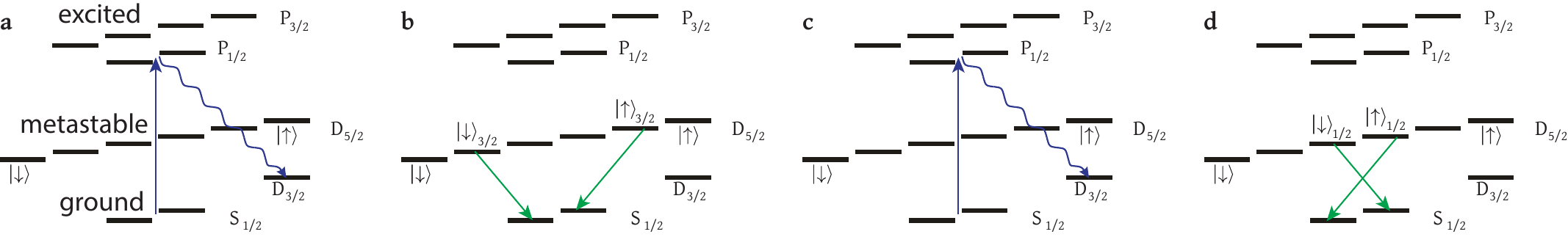}
    \caption{\textbf{Coherent erasure conversion of error states.} The non-qubit (kitten) $D_{5/2}$ population is converted from leakage to erasure by transferring it to the $S_{1/2}$ and $D_{3/2}$ manifolds and performing an FC. (a) To prevent any initial $S_{1/2}$ population from accidentally being shelved, we first pump it to $D_{3/2}$ by applying just 397\,nm light. (b) $\ket{\downarrow}_{3/2}$ and $\ket{\uparrow}_{3/2}$ population is driven down to $S_{1/2}$ with 729\,nm laser pulses. Steps (a) and (b) are then repeated to make up for imperfect pulse fidelities. (c) That population is then pumped to $D_{3/2}$ to prevent reshelving. (d) Finally, we drive $\ket{\downarrow}_{1/2}$ and $\ket{\uparrow}_{1/2}$ population to $S_{1/2}$ with 729\,nm laser pulses. Steps (c) and (d) are repeated before the FC.}
    \label{fig:coherent_erasure}
\end{figure*}

\subsection{Entangling gates}
Entanglement can be generated using $ZZ$ geometric phase gates, which advance the phase of just the $\ket{\downarrow\uparrow}$ and $\ket{\uparrow\downarrow}$ states by $\pi/2$, driven by stimulated Raman transitions~\cite{Leibfried2003,quinn2026high}, in which
case the error floor is set by spontaneous Raman scattering (SRS)~\cite{Gaebler2016,ballance2016}. Based on branching ratios out of the $P$ states, this process typically leaves population in the electronic ground state, so for ground-state qubit encodings, it primarily causes bit and phase flip errors as well as leakage that requires Hilbert space shuttling to be detected~\cite{Hayes_Quantinuum_repumping_PRL_2020}. For metastable qubits on the other hand, a strong branching ratio to the ground state means that most ($>94\%$ in singly-ionized calcium, see Fig.~\ref{fig:branching_ratios}) SRS events cause leakage that is easily erasure-convertible as described above. 

In the spin-5/2 cat encoding used here, a single SRS event cannot bridge the angular momentum gap between the two qubit states, meaning that there is no first-order mechanism for bit flip errors to occur during the gate. Instead, as we discuss in Sec.~\ref{sec:pumping}, SRS can cause dephasing and leakage to the `kitten' states, which we label $\ket{\downarrow,\uparrow}_{3/2}\equiv\ket{D_{5/2},m_J=\pm3/2}$ and $\ket{\downarrow,\uparrow}_{1/2}\equiv\ket{D_{5/2},m_J=\pm1/2}$. This population can be coherently driven to the $S_{1/2}$ sublevel with narrow-linewidth, state-selective 729\,nm laser pulses (see Fig.~\ref{fig:coherent_erasure}) with an average efficiency of $0.9963(3)$, at which point they can either be erasure-converted, raising the erasure fraction to $>96\%$, or coherently corrected as described in the next section. In addition, it is possible to drive the $ZZ$ gate with purely $\sigma^+$- or $\sigma^-$-polarized laser beams, which only couple to one of the qubit states and therefore cause strongly biased erasure errors. In Sec.~\ref{sec:pumping}, we study spontaneous scattering of a $\sigma^+$-polarized beam and estimate an erasure bias of about 1000 during a two-qubit maximally entangling gate.

The magnetic field sensitivity of qubits within the $D_{5/2}$ manifold grows linearly with their angular momentum separation, but the bit-flip rate decreases exponentially because it depends on the probability of an increasing amount of scattering events happening during a decreasing amount of time. In Sec.~\ref{sec:pumping}, we estimate a Pauli bias, that is the ratio of phase flips to bit flips, of $1.8(2)\times10^{11}$ during a fully-entangling two-spin-5/2 cat qubit logic gate. This decreases to $4.1(2)\times10^9$ if magnetic field noise is reduced to the point where dephasing is dominated by Rayleigh scattering.

The $ZZ$ gate we propose is naturally Pauli bias-preserving and can be used to construct a universal, bias-preserving gate set~\cite{Aliferis_biasCZ,brooks2013,vuillot2026quantumnondemolitionmeasurementspractical,Mehta2026}. A bias-preserving $CNOT$ (or $H$) gate would simplify several circuits required for fault tolerance~\cite{tuckett2018,guillaud2019,chamberland2022} and has been proposed for cat qubits in superconducting cavities~\cite{Puri2020} and in Rydberg atoms~\cite{omanakuttan2024faulttolerant}, but an experimental demonstration in any platform is still outstanding. We conjecture that such a gate implementation may be possible within the $D_{5/2}$ manifold but leave this for future investigation.

\subsection{Single-qubit gates}
At our bias field of 1.5\,G, each pair of adjacent sublevels in the $D_{5/2}$ manifold are separated by the same splitting of $\omega\approx2\pi\times2.63$\,MHz, so logical $X$ and $Y$ gates can be implemented by driving $SU(2)$ rotations of the full $D_{5/2}$ manifold with a single RF tone. As we explore in Sec.~\ref{sec:rotation}, timing or power miscalibrations of these gates cause leakage to the intermediate $D_{5/2}$ sublevels. This is in contrast with the more typical direct coupling between qubit states, in which case miscalibrations lead to bit-flip errors. We can erasure-convert this leakage, which implements a simplified version of the certified quantum gates proposal in Ref.~\cite{campbell2020certified}, or correct it as described in the next section. The same analysis also applies for certain other coherent error mechanisms, including off-resonant carrier driving which can limit gate speeds~\cite{saner2023breaking}. Fractional rotation gates can be implemented using either quantum optimal control~\cite{norris2012,Omanakuttan_Deutsch_10_level_Sr_PRAletters_2021} or higher-order stimulated Raman transitions~\cite{gregory2026four}, although we leave the exploration of these methods and their potential to be bias-preserving to future work.

\section{Autonomous error correction}
\label{sec:protocol}

\begin{figure*}[t]
    \centering
    \includegraphics[width=0.9\linewidth]{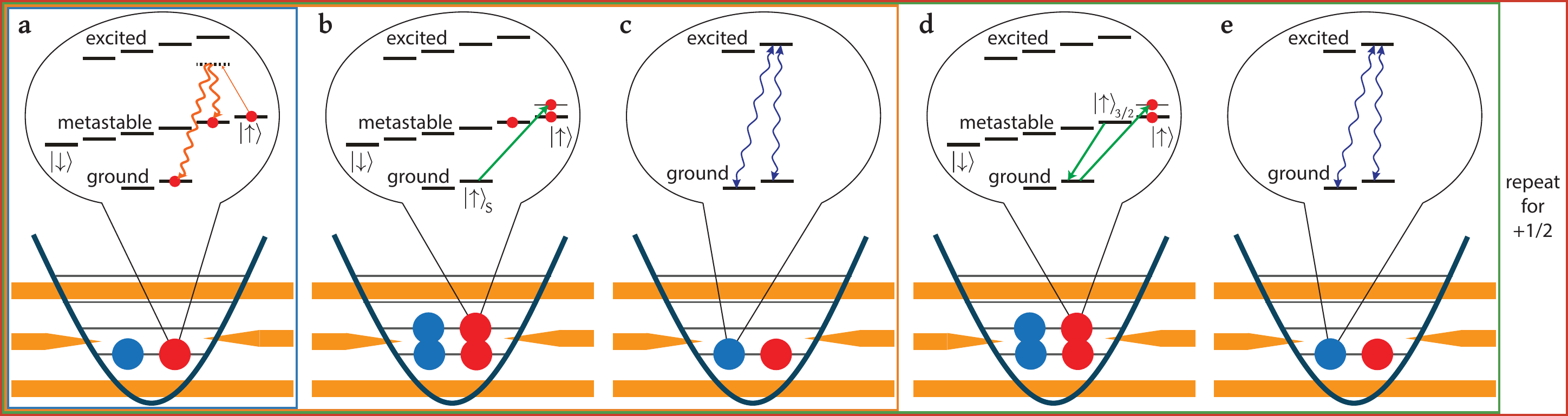}
    \caption{\textbf{Population error correction with sympathetic cooling.} Maximal experimental sequence with the $D_{3/2}$ manifold suppressed for clarity. (a) Spontaneous scattering during a gate causes leakage out of $\ket{\uparrow}$. Scatter to $\ket{\downarrow}_{1/2}$ is suppressed for clarity. (b) Converting $\ket{\uparrow}_S$ population into a motional excitation with a blue sideband pulse. (c) Sympathetic EIT cooling removes the error. (d) Writing $\ket{\uparrow}_{3/2}$ population to the motion with a pulse sequence driving $\ket{\uparrow,0}_{3/2}\rightarrow \ket{\uparrow,0}_{S} \rightarrow \ket{\uparrow,1}_{5/2}$. (e) Sympathetic EIT cooling to remove the error-induced entropy. Similar operations are used to address $\ket{\uparrow}_{1/2}$ population. The colored boxes denote different sub-sequences corresponding to measured erasures and $\ket{\downarrow}_{5/2}$ population in Fig.~\ref{fig:scatter_cooling_results}(a).}
    \label{fig:scatter_cooling_protocol}
\end{figure*}
Although the logical performance enhancement provided by an erasure bias is well-established numerically, FCs are generally the slowest operation in a quantum processor and tend to significantly heat the ion chain~\cite{Rasmusson2024}, which can have deleterious effects on subsequent coherent operations. In addition, correction of an erasure error requires recovery of both phase and state information, typically involving multiple entangling gates across a multi-qubit array~\cite{grassl1997codes}. We can instead offload the recovery of the state information onto a single data ion using autonomous error correction, which was recently used to extend the coherence time of logical qubits encoded in the $D_{5/2}$ manifolds of single trapped calcium ions~\cite{DeBry2026,Li2026}. In the case of SRS, this will convert leakage errors into dephasing rather than erasure, potentially enabling the use of classical repetition codes as a second layer of error correction given the expected rarity of bit flips in this encoding~\cite{omanakuttan2024faulttolerant} (see Sec.~\ref{sec:pumping}). It should be able to fully correct $X$ and $Y$ miscalibration errors although we were not able to directly characterize this due to the short coherence time of our current system.

Recovery of the logical state populations is enabled by the fact that first- (second-)order rotation errors bring $\ket{\downarrow}_{5/2}$ to $\ket{\downarrow}_{3/2}$ ($\ket{\downarrow}_{1/2}$); SRS spreads population between $\ket{\downarrow}_{5/2}$, $\ket{\downarrow}_{3/2}$, $\ket{\downarrow}_{1/2}$, and $\ket{\downarrow_S}_{1/2}\equiv\ket{S_{1/2},m_J=-1/2}$; and the mirrored situations hold true for $\ket{\uparrow}_{5/2}$. In short, the logical qubit states have disjoint sets of first-order error states for the mechanisms we consider. We can thus convert the elecronic state population errors into motional excitations by driving phonon-adding sidebands on the narrow, state-resolved 729\,nm $\ket{\downarrow_S}_{1/2}\rightarrow\ket{\downarrow}_{5/2}$ and $\ket{\uparrow_S}_{1/2}\rightarrow\ket{\uparrow}_{5/2}$ transitions. As an example (diagrammed in Fig.~\ref{fig:scatter_cooling_protocol}), if the targeted motional mode is cooled to the ground state after an SRS event out of $\ket{\downarrow}_{5/2}$, the data qubit and the motional mode will be in the mixed state
\begin{equation}
\begin{split}
\rho_0=(\textrm{N}_{5/2}\ket{\downarrow}\bra{\downarrow}_{5/2}+\textrm{N}_{3/2}\ket{\downarrow}\bra{\downarrow}_{3/2}\\+\textrm{N}_{1/2}\ket{\downarrow}\bra{\downarrow}_{1/2}+\textrm{N}_S\ket{\downarrow_S}_{1/2}\bra{\downarrow_S}_{1/2})\otimes\ket{0}\bra{0}
\end{split}
\end{equation}
where $\textrm{N}_x$ is the state population in a given state based on branching ratios. After the sideband pulses, the state is
\begin{equation}
\begin{split}
\rho_1=\textrm{N}_{5/2}\ket{\downarrow0}\bra{\downarrow0}_{5/2}+\textrm{N}_{3/2}\ket{\downarrow0}\bra{\downarrow0}_{3/2}\\+\textrm{N}_{1/2}\ket{\downarrow0}\bra{\downarrow0}_{1/2}+\textrm{N}_{S}\ket{\downarrow1}\bra{\downarrow1}_{5/2}
\end{split}
\end{equation}
where $n=0$ and $1$ refer to the occupation of the mode in question. Any non-motional ground state population before the sideband pulse, including that caused by the photon recoil, will result in $\ket{\downarrow}_{5/2}$ population being pulled down to $\ket{\downarrow_S}_{1/2}$, which we can convert into an erasure error using the techniques described in the previous section~\cite{DeBry2026}. In the future, this error source can be mitigated by driving second-order sidebands, using a stiffer trap to lower cooling limits and the Lamb-Dicke parameter~\cite{xu20253d}, or instead swapping leakage information onto an ancilla ion that then undergoes optical pumping~\cite{chow2024circuit}.

Sympathetic ground-state cooling via a co-trapped ground-state ion erases the motional excitation, leaving behind the state
\begin{equation}
\begin{split}
\rho_2=(\textrm{N}_{5/2}+\textrm{N}_S)\ket{\downarrow0}\bra{\downarrow0}_{5/2}+\textrm{N}_{3/2}\ket{\downarrow0}\bra{\downarrow0}_{3/2}\\+\textrm{N}_{1/2}\ket{\downarrow0}\bra{\downarrow0}_{1/2}.
\end{split}
\end{equation}
Next, the $\ket{\downarrow}_{3/2}$ population can be recovered by coherently driving it to $\ket{\downarrow}_{5/2}$ with a carrier 729\,nm laser $\pi$ pulse and repeating the motional writing and cooling steps. Recovery of the $\ket{\downarrow}_{1/2}$ population follows in the same way. Erasure conversion with an FC can be put off until the end of the sequence by optically pumping all residual $S_{1/2}$ population to the $D_{3/2}$ manifold between each cooling period and the subsequent 729\,nm operations. This has the added benefit of preventing unshelved data ion $S_{1/2}$ population from being reshelved into a kitten state during a subsequent carrier pulse.

The same sequence, omitting the initial $S_{1/2}$ population correction, can fully correct over- and under-rotations of $X$ and $Y$ gates. Ref.~\cite{DeBry2026} demonstrated the correction of $J_X$ errors, which in their context were decoded logical $J_Z$ errors, culminating in a longer logical coherence time than their physical baseline. In our current system, the sideband pulse times ($\sim170$\,\textmu s), FC, and spin-5/2 coherence times are of similar order, leading to strong dephasing during our correction protocol and preventing overall break even performance. However, these limitations can be addressed with well-known experimental upgrades to the magnetic shielding~\cite{coherenceImprovement} and 729\,nm laser power and stability~\cite{Flhmann2019} and should not be misunderstood as a fundamental shortcoming of this encoding.

\section{Experimental Results}
\label{sec:results}

We perform experiments on either one or two \ca ions trapped in a four-rod rf Paul trap. At the beginning of every experimental shot, we Doppler and electromagnetically-induced transparency (EIT) cool~\cite{Morigi2000} all modes of the ions' motion to $\bar{n}\approx0.1$ and optically pump their electronic population to the $\ket{\uparrow}_S\equiv\ket{S_{1/2},m_J=+1/2}$ state. To prepare the data ion in a particular sublevel of the metastable $D_{5/2}$ manifold, we apply a narrowband, 729\,nm laser beam that coherently drives population from $S_{1/2}$ to the desired preparation state. When there is a single ion in the trap, we drive a $\pi$ pulse and then perform a 500\,\textmu s FC to confirm successful state preparation~\cite{sotirova2024high}. When working with two co-trapped ions for sympathetic cooling experiments, we instead use a $\pi/2$ pulse and a 1\,ms FC, with successful preparation of a mixed-manifold crystal heralded by a single bright ion detection. In either case, if the desired FC outcome is not found, we repeat the state preparation procedure starting from Doppler cooling.

At the end of each experiment shot, we perform a leakage detection FC to tag erasure errors. If the data ion is dark during this FC, we apply a 729\,nm $\pi$ pulse to deshelve $\ket{\downarrow}_{5/2}$, do another FC, and then pump all $S_{1/2}$ population in either ion to $D_{3/2}$. This process is repeated for each $D_{5/2}$ sublevel. Every experiment is repeated until a preset number, typically 100 or 1,000, of non-erasure state detections occur to ensure sufficient statistics for the $D_{5/2}$ population measurements.

\subsection{Spontaneous Raman scattering errors}
\label{sec:pumping}

\begin{figure*}[t]
    \centering
    \includegraphics[width=0.8\linewidth]{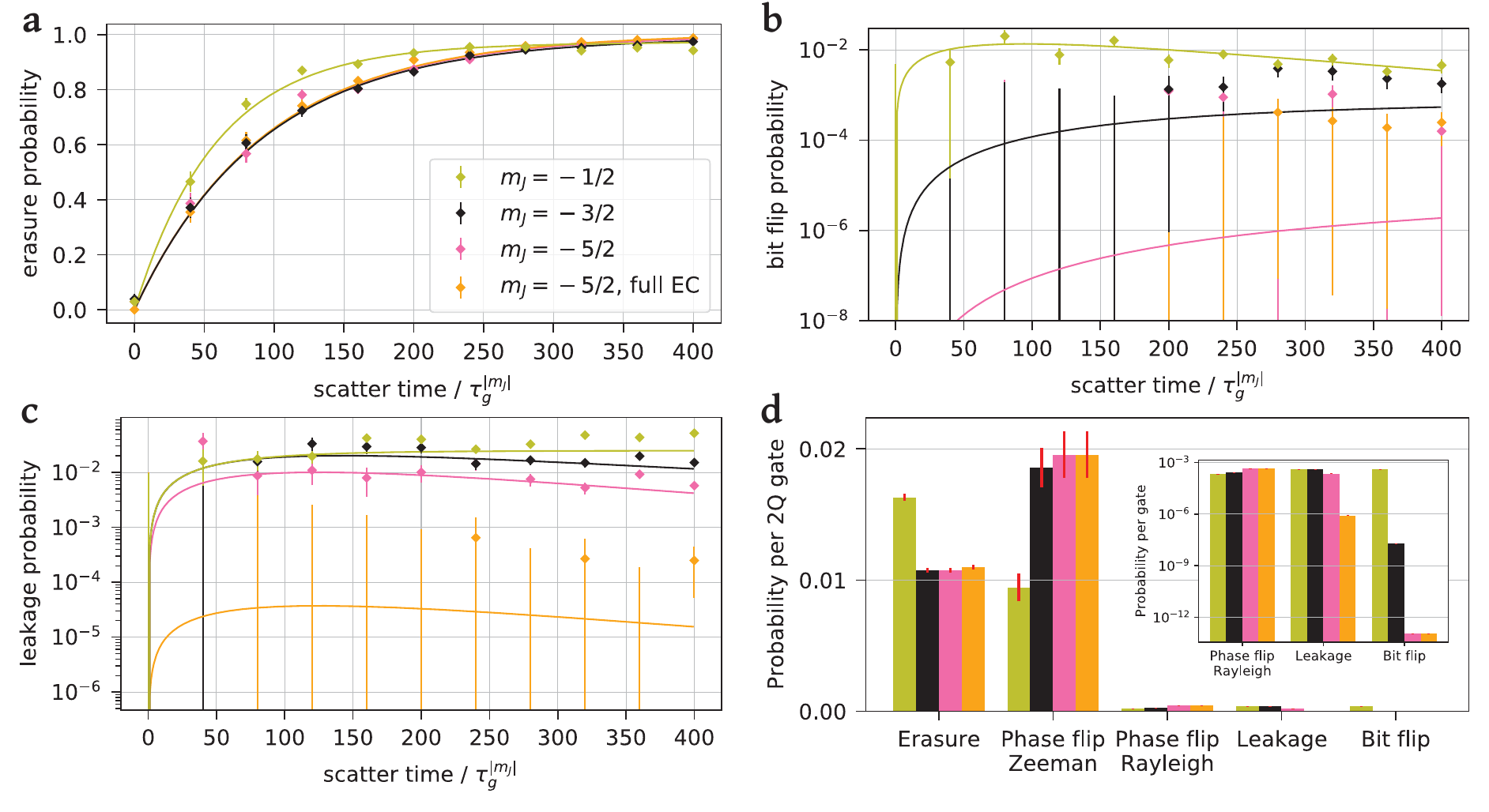}
    \caption{\textbf{Error biases of spontaneous scattering events.} (a) Erasure, (b) bit flip probabilities, and (c) leakage to non-qubit $D_{5/2}$ sublevels  per maximally-entangling gate driven by 852\,nm Raman laser beams for different initial $D_{5/2}$ sublevels and erasure conversion protocols. Solid lines were calculated using a numerical simulation with a single free parameter, the scattering rate out of the $m_J=-5/2$ sublevel ($7.7(1)\times10^{-4}$ \textmu s$^{-1}$), which was fit to only the pink erasure data. (d) Estimates of each error type probability due to spontaneous Raman scattering and the magnetic field environment in our trap during a two-qubit maximally entangling gate for each spin cat encoding.}
    \label{fig:scatterErasure_results}
\end{figure*}

Trapped-ion qubits are most commonly manipulated and entangled using laser-driven stimulated Raman transitions, which provide excellent phase stability~\cite{Inlek2014} and straightforward individual addressing~\cite{Hffner2005}. This control scheme relies on off-resonant, virtual couplings to short-lived excited states and is thus susceptible to spontaneous scattering errors, which were the leading sources of infidelity in the best Raman-based entangling gates between trapped ions~\cite{Gaebler2016,ballance2016}. By applying lasers detuned from the 854\,nm resonance, we couple to the $P_{3/2}$ manifold, which has a lifetime of 6.64(4)\,ns~\cite{Meir2020} and branching ratios of $r_{S_{1/2}}=0.9347(3)$, $r_{D_{3/2}}=0.00661(4)$, and $r_{D_{5/2}}=0.0587(2)$~\cite{gerritsma2008precision}. The first two decay pathways are trivially erasure-convertible as discussed above, but the type of error caused by decay back to the $D_{5/2}$ manifold depends on the qubit encoding.

\subsubsection{Projected entangling gate error biases}

In previous work~\cite{quinn2026high}, we used $\ket{\uparrow}_{5/2}$ and $\ket{\uparrow}_{3/2}$ as our qubit states and drove an entangling gate with $\sigma^-$-polarized light. Under these conditions, based on Clebsch-Gordan coefficients and ignoring additional polarization components that did not contribute to the entangling mechanism, a single scattering back to the $D_{5/2}$ manifold has a 8/15 chance of preserving the qubit state population, a 2/15 chance of flipping the qubit state, and a 1/3 chance of causing leakage out of the qubit subspace but still within the $D_{5/2}$ manifold. Here, we study the error structure produced by the spontaneous Raman scattering for the three $Z$-basis spin cat encodings available in the $D_{5/2}$ manifold. We expect qualitatively similar behavior to the previous encoding from the spin-1/2 cat ($\ket{\uparrow}_{1/2}$ and $\ket{\downarrow}_{1/2}$) whereas the larger angular momentum separations of the spin-3/2 ($\ket{\uparrow}_{3/2}$ and $\ket{\downarrow}_{3/2}$) and spin-5/2 ($\ket{\uparrow}_{5/2}$ and $\ket{\downarrow}_{5/2}$) qubit states prevents a single electric dipole photon scatter from flipping the qubit state.

In order to enable faster gates than demonstrated in Ref.~\cite{quinn2026high} and to provide a stronger scattering signal for these measurements, we apply a 15\,mW, $\sigma^+$-polarized, 852\,nm laser beam to the ion that is $+860$\,GHz detuned from resonance with the $D_{5/2}\leftrightarrow P_{3/2}$ transition. The maximally-entangling two-qubit light shift gate time when driving an out-of-phase mode is~\cite{Leibfried2003}
\begin{equation}
    \tau_g^{(m_J)}=\frac{4\pi}{\eta(\Delta_{+m_J}-\Delta_{-m_J})}
\end{equation}
where $\Delta_{m_J}$ is the two-beam light shift imparted on level $\ket{D_{5/2},m_J}$ and the Lamb-Dicke parameter $\eta=0.086$ assuming we are able to split the single $852$\,nm beam used here into two equal-intensity, counter-propagating beams with a 45$^\circ$ angle relative to the 1.88\,MHz radial secular mode they address. This would represent a reasonably efficient use of the available laser power and result in approximate values of $\tau_g^{(5/2)}=15$\,\textmu s, $\tau_g^{(3/2)}=25$\,\textmu s, and $\tau_g^{(1/2)}=76$\,\textmu s. The spin-5/2 cat qubit has the shortest gate time because its states have the largest difference in Clebsch-Gordan coefficients.

We prepare the ion in $\ket{\downarrow}_{1/2}$, $\ket{\downarrow}_{3/2}$, or $\ket{\downarrow}_{5/2}$ and, after a variable scattering time, perform leakage and $D_{5/2}$ population detection. For initial state $\ket{\downarrow}_{-m_J}$, we define a bit flip error as the measured $\ket{\downarrow}_{+m_J}$ population and a leakage error as the total measured population in the non-qubit $D_{5/2}$ manifold as defined for each encoding. The results are presented in Fig.~\ref{fig:scatterErasure_results}, where the scattering time is normalized by the maximally-entangling gate time for each encoding. We generally find good agreement between the data and a simple numerical simulation based on known branching ratios and a fit of the erasure rate when scattering out of $\ket{\downarrow}_{5/2}$ and omitting the intermediate state conversion.

Based on these simulations and the data in Fig.~\ref{fig:scatterErasure_results}, the erasure probability during a single two-qubit gate is consistent between the spin-5/2 and spin-3/2 encodings ($0.0108(2)$) because their $\ket{\uparrow}$ states do not couple to the gate laser and so the differences in their gate times and scatter rates perfectly cancel. On the other hand, the spin-1/2 qubit has a higher per-gate erasure probability of $0.0163(3)$ because both states couple to the gate laser. For the spin-5/2 cat qubit, we repeat the experiment with the addition of 729\,nm-based conversion of the non-qubit $D_{5/2}$ population and find a slightly increased per-gate erasure probability of $0.0110(2)$ consistent with the branching ratios to $\ket{\downarrow}_{3/2}$ and $\ket{\downarrow}_{1/2}$ (see Fig.~\ref{fig:branching_ratios}).

Similarly, we estimate leakage probabilities of $4.07(6)\times10^{-4}$, $4.02(7)\times10^{-4}$, and $2.23(4)\times10^{-4}$ per gate for the spin-1/2, spin-3/2, and spin-5/2 encodings without $D_{5/2}$ leakage conversion. Based on the average efficiency of this additional conversion, we expect the spin-5/2 leakage probability to decrease to $8.3(1)\times10^{-7}$, which is beyond the resolving power of these measurements. The bit flip probabilities have the greatest difference between the encodings, with $4.05(6)\times10^{-4}$, $1.93(6)\times10^{-8}$, and $\gtrsim10^{-13}$ per gate. The measured bit flips probabilities are much higher than the theory curves for the spin-5/2 qubit, which we attribute to imperfect state preparation rather than true bit flips caused by spontaneous scattering.

Although we cannot directly detect Rayleigh scattering, the rate is simple to predict based on Clebsch-Gordan coefficients and the measurements presented here. Such events can cause dephasing at a rate dependent on the difference in scatter rate between the two qubit states~\cite{ozeri2007errors}. If we assume that all Rayleigh scattering events cause a dephasing error, the dephasing probabilities per gate are $2.03(3)\times10^{-4}$, $2.68(4)\times10^{-4}$, and $4.47(7)\times10^{-4}$ for the spin-1/2, spin-3/2, and spin-5/2 qubits, respectively. Thus, the estimated spin-5/2 erasure fraction with intermediate state conversion for spontaneous Raman scattering errors is $0.961(1)$. This is significantly higher than the best measured erasure fraction of $0.33$ in a neutral atom experiment~\cite{ma2023high}, which was limited by population getting lost in as-yet unidentified energy levels. While it is a small gain over our previous encoding~\cite{quinn2026high} in an absolute sense, it has been shown that surface code thresholds increase sharply as the erasure fraction approaches 1, providing a much stronger improvement in logical performance at reasonable code distances~\cite{Wu_Puri_Thompson_2022_Nature_erasure}. If we additionally consider dephasing due to magnetic field noise in our system, which generates phase flip probabilities per gate of $0.009(1)$, $0.019(1)$, and $0.020(2)$ for each qubit encoding, the erasure bias decreases to $0.35$. This error source can be suppressed by orders of magnitude in future systems by installing magnetic shielding~\cite{coherenceImprovement} or using nuclear spin manifolds~\cite{yang2025minute,gilbreth2026yttrium}.

\begin{figure*}[t]
    \centering
    \includegraphics[width=0.9\linewidth]{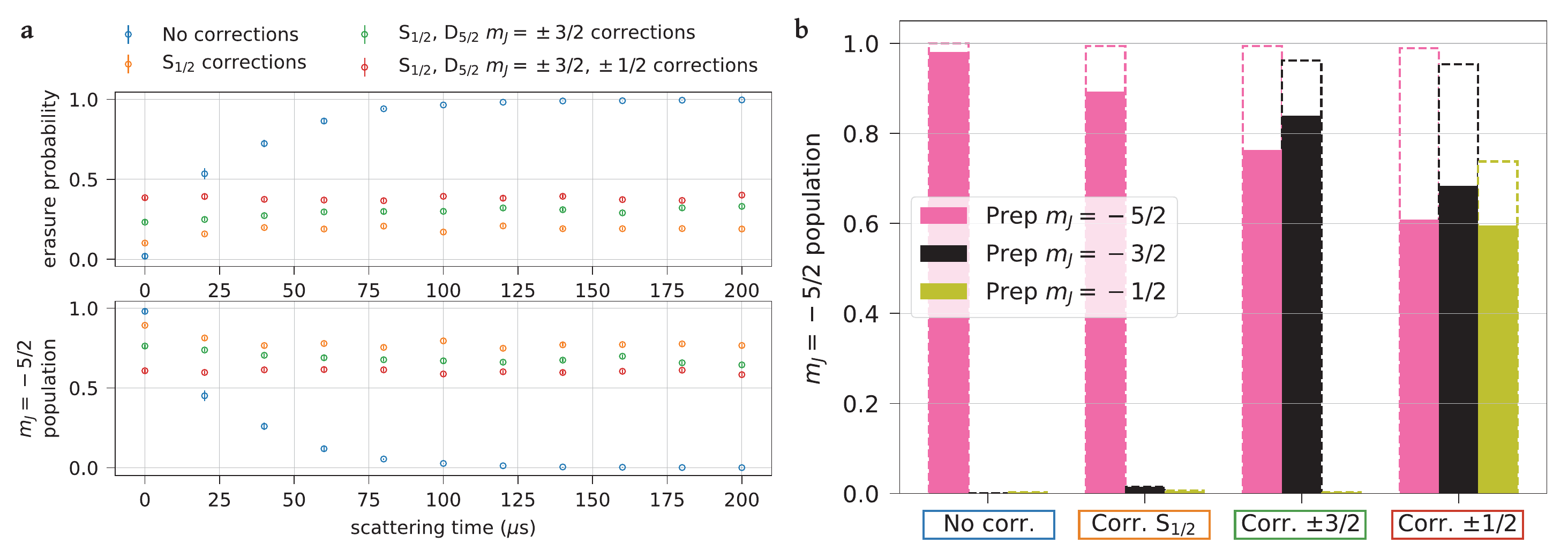}
    \caption{\textbf{Sympathetic cooling correction of spontaneous Raman scattering.} (a) Erasure probabilities (top) and $\ket{\downarrow}_{5/2}$ population (bottom) after initialization in $\ket{\downarrow}_{5/2}$, a variable amount of 854\,nm scattering time, and various rounds of motional writing and sympathetic cooling-based correction. (b) $\ket{\downarrow}_{5/2}$ population values after various correction sequences for different initial states. Solid bars are the raw populations and the dashed lines represent the erasure post-selected values.}
    \label{fig:scatter_cooling_results}
\end{figure*}

It is also worth noting that increasing the single-photon detuning from $P_{3/2}$ reduces the overall scatter rate, which in turn reduces the frequency of each type of error per gate at the cost of more dephasing unless the beam intensity can be increased to make up for the detuning change. In addition, if the detuning is also changed from blue to red, the spontaneous scattering branching ratios change favorably. With the $-44$\,THz detuning employed in Ref.~\cite{quinn2026high}, $r_{S_{1/2}}=0.9470(3)$, $r_{D_{3/2}}=0.00537(3)$, and $r_{D_{5/2}}=0.0476(2)$~\cite{kang2023quantum} which would increase our maximum theoretical erasure fraction to $0.9682(3)$.

In addition to the strong bias towards erasures, our residual errors demonstrate a strong Pauli bias towards phase flips. This increases as the spin cat states move further apart, with the ratio of phase flip to bit flip errors increasing from $23(2)$ to $9.6(8)\times10^5$ to $1.8(2)\times10^{11}$ (or $0.50(1)$ to $1.39(5)\times10^4$ to $4.1(2)\times10^9$ if magnetic field noise can be eliminated).

A final interesting feature of this system's error structure is that our choice of a single $\sigma$ polarization realizes a biased erasure channel~\cite{sahay2023high} where one of the qubit states, namely $\ket{\downarrow}_{5/2}$ for $\sigma^-$ polarization, is much more likely to generate an erasure error than the other qubit state. This will be true so long as the spontaneous scattering rate is significantly greater than the natural decay rate, which effects both qubit states equally. For the $852$\,nm laser parameters used here, $\ket{\downarrow}_{5/2}$ population would account for an estimated $\approx99.9\%$ of the total erasure errors, limited by natural decay of the metastable $\ket{\uparrow}_{5/2}$ state. The $-44$\,THz single-photon detuning Raman case is less biased but has an overall lower error rate, providing an interesting optimization problem with the ideal operating point for logical performance likely laying somewhere in between these two extremes. In addition, a different polarization choice can reduce the dephasing rate due to Rayleigh scattering at the cost of sacrificing the bias within erasures, representing another optimization that will require a logical-level study.

\subsubsection{Sympathetic cooling correction of population error}

As a proof of principle, we first prepare the data ion in $\ket{\downarrow}_{5/2}$, then Doppler and EIT cool the crystal via the coolant ion, which finally gets pumped into the $D_{3/2}$ manifold. Next, we illuminate the ions with a -20\,GHz detuned, $\sigma^-$-polarized 854\,nm laser beam for a variable amount of time to induce spontaneous scattering. This change in wavelength reduces scattering out of the $D_{3/2}$ manifold, which is roughly equal to the $D_{5/2}$ scattering rate for the $852$\,nm beam illumination and would negate our manifold separation for individual ion addressing strategy. In a future system, individual addressing courtesy of tightly focused Raman lasers beams would avoid this problem entirely. This, along with a narrowband source of 732\,nm radiation, would also enable the correction of scattering to the $D_{3/2}$ manifold, which in this work is included in the erasure measurements.

Just as before, the $\ket{\downarrow}_{5/2}$ state depopulates and the erasure probability approaches unity as the scattering time increases (see blue data in Fig.~\ref{fig:scatter_cooling_results}(a)). If we follow the scattering period with 729\,nm $\pi$-pulses tuned to the $\ket{\downarrow0}_{S}\rightarrow\ket{\downarrow1}_{5/2}$ and $\ket{\uparrow0}_{S}\rightarrow\ket{\uparrow1}_{5/2}$ transitions, the erasure-postselected $\ket{\downarrow}_{5/2}$ population is largely restored and the erasure probability saturates to a finite value  (see orange data in Fig.~\ref{fig:scatter_cooling_results}(a)). With no scattering time, the correction reduces the measured $\ket{\downarrow}_{5/2}$ population to $0.893(9)$ and induces an erasure probability of $0.102(9)$, roughly consistent with the temperature of the motional mode after EIT cooling. We measure a small probability of 0.005(2) to populate any other $D_{5/2}$ sublevel, which is on the order of our state preparation and measurement (SPAM) infidelity.

As the scattering time progresses, this source of erasure decreases since there is less $\ket{\downarrow}_{5/2}$ population to be deshelved, but we observe that the erasure probability actually increases because the finite fidelity of our sideband $\pi$-pulses means that population gets left behind in the $S_{1/2}$ manifold. This fidelity is mainly limited by magnetic field-induced dephasing, as the pulse takes 170\,\textmu s and the transition's non-echo coherence time is just $T_2^*=426(13)$\,\textmu s. We thus expect major performance enhancements as a result of forthcoming laser power and magnetic field stabilization upgrades. 

After 200\,\textmu s of scattering, the correction pulses increase the erasure-postselected $\ket{\downarrow}_{5/2}$ population from $7(2)\times10^{-4}$ to $0.77(1)$ and reduces the erasure probability from $0.9963(3)$ to $0.19(1)$, which is more than a $5\times$ decrease in the total population (i.e., non-dephasing) error. The remaining population in other $D_{5/2}$ sublevels is consistent with the expected branching ratios to those states.

We can also recover the populations in the intermediate $D_{5/2}$ levels by sympathetically Doppler and EIT cooling the ion crystal after the $S_{1/2}$ recovery 729\,nm pulses and applying additional recovery operations. To address $\ket{\downarrow}_{3/2}$ and $\ket{\uparrow}_{3/2}$, we pump all $S_{1/2}$ population into $D_{3/2}$, apply two pulses of 729\,nm light performing the map $\ket{\uparrow0}_{3/2}\rightarrow\ket{\uparrow0}_S\rightarrow\ket{\uparrow1}_{5/2}$, pump to $D_{3/2}$ again, and drive $\ket{\downarrow0}_{3/2}\rightarrow\ket{\downarrow0}_S\rightarrow\ket{\downarrow1}_{5/2}$ with more 729\,nm pulses. This produces the green data in Fig.~\ref{fig:scatter_cooling_results}(a) and degrades performance overall because the additional erasure due to imperfect cooling overwhelms the small population targeted by this recovery. Finally, we add on the equivalent sequence for the $\ket{\downarrow}_{1/2}$ and $\ket{\uparrow}_{1/2}$ (see red data in Fig.~\ref{fig:scatter_cooling_results}(a)), which suffers from the same limitation.

\begin{figure*}[t]
    \centering
    \includegraphics[width=0.8\linewidth]{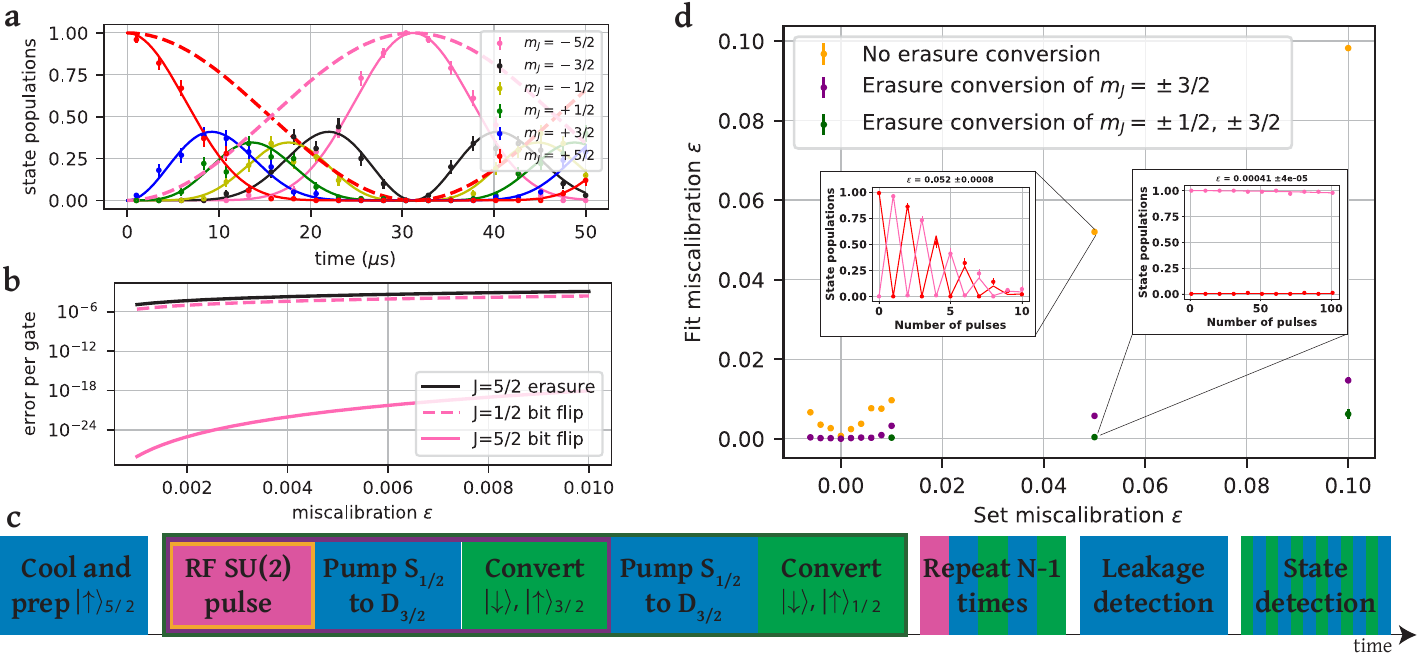}
    \caption{\textbf{Erasure conversion of $\pi$ pulse miscalibration errors.} (a) Spin-5/2 (data and solid lines) and spin-1/2 (dashed lines) $SU(2)$ dynamics driven by an RF magnetic field. Away from full transfer, the spin-1/2 system maintains population in the original state while the spin-5/2 system leaks into the intermediate states. (b) Relative probability of different error types versus the $\pi$ pulse timing miscalibration. Bit flips are strongly suppressed in the spin-5/2 system at the expense of a higher overall error rate dominated by erasure. (c) Pulse sequence for miscalibration erasure conversion experiments. After each RF pulse, we either proceed, erasure convert just $\ket{\downarrow}_{3/2}$ and $\ket{\uparrow}_{3/2}$ population, or convert all intermediate $D_{5/2}$ sublevel population. (d) Fit miscalibration versus set miscalibration for different amounts of erasure conversion. Insets show example fits of qubit population versus number of pulses, which provide the data plotted in the full-size figure.}
    \label{fig:pipulseerasure}
\end{figure*}

To more clearly resolve the efficacy of the intermediate state recovery, we repeat the no-scatter experiments with preparation in $\ket{\downarrow}_{5/2}$, $\ket{\downarrow}_{3/2}$, and $\ket{\downarrow}_{1/2}$ states and each stage of population recovery in succession. The results are presented in Fig.~\ref{fig:scatter_cooling_results}(b), where it is clear that most of the population can be recovered although it is limited by the finite fidelity of the carrier pulses out of the erroneous $D_{5/2}$ states and the sideband pulses back to the logical states. The former can be improved via laser upgrades or repetitive correction of the intermediate states (assuming erasure can be sufficiently reduced) while the latter can be targeted with improvements discussed in several other places in this manuscript.

Applying this technique to spontaneous Raman scattering errors converts leakage into dephasing and thus does not directly decrease the overall error rate. However, mid-circuit measurements are typically slow and cause significant heating of the ion chain~\cite{Rasmusson2024}, potentially making it advantageous to skip the erasure conversion FCs in favor of relying on an overlying QEC code engineered for Pauli bias to correct dephasing. On the other hand, purely $J_X$ and $J_Y$ errors can be fully corrected by this technique~\cite{DeBry2026,Li2026}.

\subsection{Coherent rotation errors}
\label{sec:rotation}

Coherent errors, including pulse time miscalibrations and off-resonant couplings, are another major source of bit-flip errors in atomic systems. In a two-level system, an $X$ or $Y$ gate corresponds to a $\pi$ pulse between the qubit states. In the simplest case of a square pulse of radiation driving with Rabi frequency $\Omega$, a miscalibration $t_\epsilon$ of the transition $\pi$ time $\tau_\pi$ causes a bit flip with probability $\sin^2(\frac{\Omega t_\epsilon}{2})$.

At our magnetic field of $\approx1.56$\,G, the energy splittings across the $D_{5/2}$ manifold are determined by the first-order Zeeman effect, making them fully degenerate and enabling covariant $SU(2)$ operations to be driven with radiation at a single frequency. This can be accomplished using two-photon transitions, so long as differential light shifts are properly nulled across the manifold, or using RF radiation. The six-level dynamics under RF driving are presented in Fig.~\ref{fig:pipulseerasure}(a), where solid lines correspond to the analytic populations~\cite{curtright2014compact}
\begin{equation}
    \textrm{P}_{m_J}=\binom{5}{\frac{5}{2}+m_J}\cos^{5+2m_J}\left(\frac{\theta}{2}\right)\sin^{5-2m_J}\left(\frac{\theta}{2}\right)
\end{equation}
where $\theta=\Omega_{5/2}t$ and $m_J$ denotes each $D_{5/2}$ sublevel. We implement $X$ and $Y$ gates between the qubit states by setting $\theta=\pi$, so timing miscalibrations now result in leakage rather than bit flips, which are suppressed to $\sin^{10}(\frac{\Omega_{5/2}t_\epsilon}{2})$.

\subsubsection{Erasure conversion}

\begin{figure*}[t]
    \centering
    \includegraphics[width=0.9\linewidth]{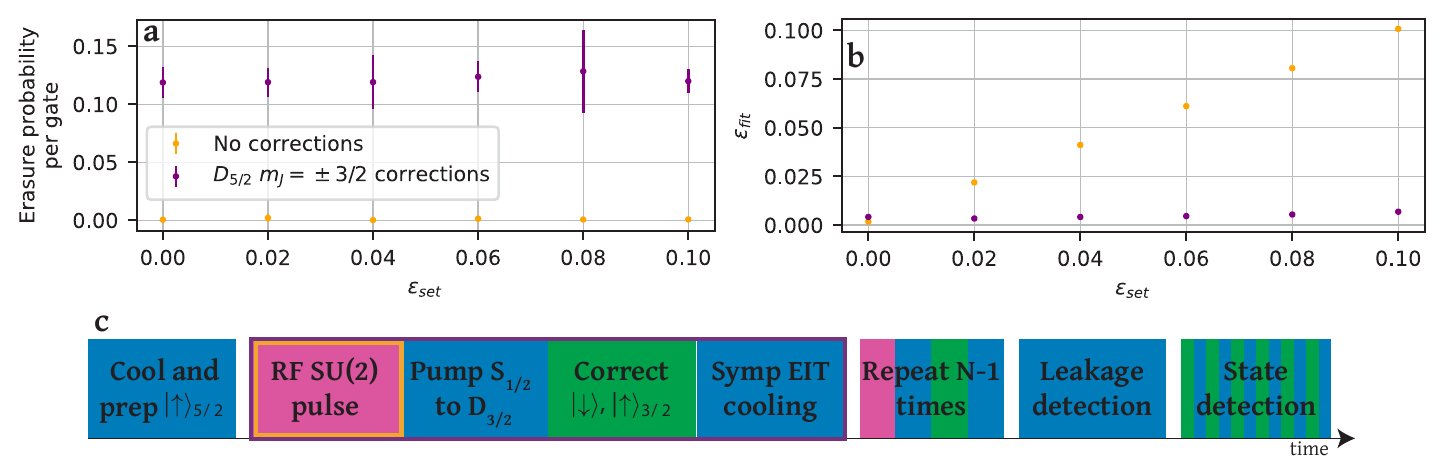}
    \caption{\textbf{Sympathetic correction of $\pi$ pulse miscalibration errors.} (a) Erasure probability per single-spin-5/2 qubit $\pi$ pulse subject to no population corrections (blue) and with correction via sympathetic cooling of $\ket{\downarrow}_{3/2}$ and $\ket{\uparrow}_{3/2}$ population after every pulse. (b) Fit $\pi$ pulse miscalibration versus the intentional miscalibration with and without corrections in the non-erasure data following (a). (c) Experimental pulse sequence with the blue and black boxes denoting the sub-sequences corresponding to the blue and black data, respectively, in (a) and (b).}
    \label{fig:miscal_cooling}
\end{figure*}

As above (see Fig.~\ref{fig:pipulseerasure}(c) for a pulse sequence including the optional erasure conversion steps), we convert leakage within $D_{5/2}$ into erasure using 729\,nm laser pulses and FCs, which serves as a lower-overhead demonstration of `certified quantum gates' as suggested in Ref.~\cite{campbell2020certified}. As a baseline, we track state populations after $n$ pulses with a timing miscalibration $\varepsilon_\textrm{set}$ relative to the calibrated $\pi$ time of 31.92(3)\,\textmu s. The population in $\ket{\uparrow}_{5/2}$ after discarding erasure errors is fit to
\begin{equation}
\textrm{P}_{+5/2}=\cos^{10}\left(\frac{n\pi(1+\varepsilon_\textrm{fit})}{2}\right)
\end{equation}
and the results follow $\varepsilon_\textrm{fit}=\varepsilon_\textrm{set}$ with no intervention (yellow data in Fig.~\ref{fig:pipulseerasure}(d)). Erasure converting just the $\ket{\downarrow}_{3/2}$ and $\ket{\uparrow}_{3/2}$ states after each pulse (purple data in Fig.~\ref{fig:pipulseerasure}(d)) dramatically improves performance in the post-selected sample, especially below $\varepsilon_\textrm{set}=0.01$, and converting all four intermediate states (dark green data in Fig.~\ref{fig:pipulseerasure}(d)) extends this behavior up to at least $\varepsilon_\textrm{set}=0.05$.

For $\varepsilon_\textrm{set}=0.01$, $\varepsilon_\textrm{fit}$ decreases from $9.68(7)\times10^{-3}$ to $2.8(4)\times10^{-4}$ when we implement full erasure conversion, which corresponds to the total post-selected population (i.e. not phase or erasure) error probability for a single gate going from $4.61(7)\times10^{-3}$ to $4(1)\times10^{-6}$ with a rejection rate of just $6(2)\times10^{-3}$. The rejection rate exceeds the pre-conversion error rate slightly due to the off-resonant driving of qubit population noted in Appendix~\ref{sec:erasure}, which can be mitigated using feedforward~\cite{li2022active} or cavity filtering~\cite{levine2018high} in future work. The remaining errant population is a combination of kitten population that was unsuccessfully detected due to finite 729\,nm pulse fidelity and undisturbed $\ket{\downarrow}_{5/2}$ or $\ket{\uparrow}_{5/2}$ population, depending on the initial state.

Assuming these technical hurdles can be overcome, the erasure error probability in the spin-5/2 system will still be $\approx5$ times higher than the bit-flip error rate in the spin-1/2 system for the same miscalibration. However, this increase in sensitivity also applies to standard calibration sequences, reducing the overhead to keep miscalibrations low and therefore mitigating some of the error. Furthermore, the spin-5/2 bit flip rate is expected to be many orders of magnitude lower, as shown in Fig.~\ref{fig:pipulseerasure}(b), which preserves the native error biases of this encoding and could lead to improved logical performance depending on the absolute error rate that is achieved. This technique can also be used to convert off-resonant carrier driving, which represents a speed limit for trapped-ion entangling gates in some systems~\cite{saner2023breaking}, and leakage from multi-photon transitions, which can directly couple the spin-5/2 cat qubit states~\cite{gregory2026four}, into erasure errors.

\subsubsection{Autonomous error correction via sympathetic cooling}

After each of 21 pulses, we correct $\ket{\downarrow}_{3/2}$ and $\ket{\uparrow}_{3/2}$ population as described above. The erasure probability per gate is now roughly constant as a function of the set miscalibration because it is dominated by imperfect ground state cooling. Applying the corrections increases this probability from an average of $0.0008(6)$ to an average of $0.121(8)$ (see Fig.~\ref{fig:miscal_cooling}). At $\varepsilon_\textrm{set}=0.1$, the corrections decrease $\varepsilon_\textrm{fit}$ from $0.1008(2)$ to $0.0068(5)$, corresponding to the total $D_{5/2}$ population error probability going from $0.1182(4)$ to $0.00058(8)$. This is just barely outside of the population breakeven regime where the induced erasure errors are less than the pre-correction population errors, which should be attainable with better ground state cooling and sideband pulse fidelities. Unfortunately, the short coherence time of the spin-5/2 qubit means that we cannot directly demonstrate that this technique preserves phase information, but this has been shown in related work~\cite{DeBry2026,Li2026}.

The remaining erasure errors are technical in nature and can be straightforwardly improved by applying ground state cooling during the correction cycle. As the temperature improves, we will become sensitive to the limited fidelity of our 729\,nm carrier and sideband pulses, which can be improved with magnetic shielding and increased laser power. These upgrades will also enable the use of second-order sidebands, which would reduce the unwanted qubit-state coupling since occupation of the second motional Fock state is $\frac{\bar{n}}{\bar{n}+1}$ lower than the first motional Fock state for a given average occupation number $\bar{n}$. Even for the EIT cooling we use in this work ($\bar{n}\approx0.13$), we expect occupations of $P_1\approx0.1$ and $P_2\approx0.01$. Looking ahead, we also anticipate that the advent of 3D-printed microscopic ion traps will make it much easier to achieve near-ground state cooling~\cite{Quinn3d,xu20253d}. Alternatively, the error information can be written onto an ancilla ion via motionally-insensitive entangling gates~\cite{Leibfried2003} and removed with optical pumping~\cite{chow2024circuit}.

\section{Summary and Outlook}
\label{sec:outlook}
In this work, we studied how  to encode a $Z$-basis spin-5/2 cat logical qubit in the metastable $D_{5/2}$ manifold of a single trapped $^{40}\textrm{Ca}^+$ ion.  Due to a very favorable energy level structure, we are able to combine strong suppression of bit flip errors with autonomous correction of amplitude damping and erasure conversion of leakage errors that are biased to a single logical state.  Erasures with a $\sim99.9\%$ bias towards the $\ket{\downarrow}_{5/2}$ state account for $>96\%$ of spontaneous photon scattering errors and leakage and bit flip error probabilities are expected to be on the order of $10^{-6}$ and $10^{-13}$, respectively, per maximally-entangling gate. We also demonstrated that the encoding is compatible with autonomous correction of a class of coherent errors, further suppressing the likelihood of bit flips. At an intentional $\pi$-time miscalibration of $10\%$, repeated correction reduced the kitten-state population from $0.1008(2)$ to $0.0068(5)$ at the cost of an average erasure probability of $0.121(8)$, which is consistent with the temperature of our ion crystal after EIT cooling.

Fully taking advantage of this error hierarchy will require reducing the overall error rate, which can be accomplished through a combination of magnetic shielding~\cite{coherenceImprovement}, an increased single-beam Raman detuning~\cite{quinn2026high}, and the use of standing wave Raman~\cite{Kolhatkar2026}. We thus expect that with several well-understood experimental upgrades and future theoretical work on error model tradeoffs and a universal, fault-tolerant gate set, this encoding can be the basis for extremely efficient logical quantum computing.

The first step will be performing the $ZZ$ gates proposed here, measuring their error structure and bias-preserving nature. In addition, several QEC primitives could be compiled more efficiently with access to bias-preserving CNOT or Hadamard gates~\cite{vuillot2026quantumnondemolitionmeasurementspractical}, which may be possible in our $d>2$ Hilbert space~\cite{omanakuttan2024faulttolerant}. We will also need to design and measure at least one non-Clifford single logical qubit gate, which should be achievable using either optimal control~\cite{norris2012,Omanakuttan_Deutsch_10_level_Sr_PRAletters_2021} or higher-order Raman transitions~\cite{gregory2026four}.

Besides technical improvements, there are several design choices that will require full circuit-level simulations to optimize logical performance. For instance, there is the option to either erasure-convert or correct (with some dephasing overhead) kitten state population. Additionally, there will likely be an ideal single-photon Raman detuning given the dephasing rate and achievable Raman laser beam intensities. Smaller detunings drive faster gates with less exposure to magnetic field noise at the cost of a higher scattering probability.

Similar studies can also assess architectural design, including the use of repetition, qLPDC, or XZZX surface codes. During idling and transport, which take up a significant chunk of the time in modern trapped-ion quantum computers~\cite{Ransford2026}, it may be beneficial to convert our logical qubit into a ground state encoding to avoid natural decay or into a different single-ion logical qubit encoding~\cite{DeBry2026,Li2026} to protect against magnetic field noise. Alternatively, several species of ions have metastable manifolds large enough to house fully-correctable logical qubits~\cite{Gross_PRL_2021_spin_code_QEC,Lim2023,Shi2026,Low2026}.

Improved performance of the autonomous correction procedure will come through two main avenues. First, improved ground state preparation can be straightforwardly achieved by implementing some form of sympathetic sideband cooling. Alternatively, 3D-printed traps~\cite{Quinn3d,xu20253d} will enable much colder temperatures to be reached via EIT cooling. Second, we can develop less temperature-sensitive techniques for the kitten-to-motion transfer such as using second-order sidebands.

\begin{acknowledgments}
\textit{Acknowledgments} ---
We acknowledge useful discussions with K. DeBry and work on the 852\,nm Raman system done by G. Gregory, E. R. Ritchie, and P. S. Nair. This research is supported in part by the NSF through the Q-SEnSE Quantum Leap Challenge Institute, Awards \#2016244 and \#2552714 and the US Army Research Office under award W911NF-24-1-0379. O.M. supported by the U.S. National Science Foundation Graduate Research Fellowship Program under Grant No. 2236419. Any opinions, findings, and conclusions or recommendations expressed in this material are those of the authors and do not necessarily reflect the views of the National Science Foundation.The data and code supporting the figures in this article are available upon reasonable request from J.O.
\end{acknowledgments}

\bibliography{main}

@PREAMBLE{
 "\providecommand{\noopsort}[1]{}" 
 # "\providecommand{\singleletter}[1]{#1}%" 
}

@Article{Evered2023,
author={Evered, Simon J.
and Bluvstein, Dolev
and Kalinowski, Marcin
and Ebadi, Sepehr
and Manovitz, Tom
and Zhou, Hengyun
and Li, Sophie H.
and Geim, Alexandra A.
and Wang, Tout T.
and Maskara, Nishad
and Levine, Harry
and Semeghini, Giulia
and Greiner, Markus
and Vuleti{\'{c}}, Vladan
and Lukin, Mikhail D.},
title={High-fidelity parallel entangling gates on a neutral-atom quantum computer},
journal={Nature},
year={2023},
month={Oct},
day={01},
volume={622},
number={7982},
pages={268-272},
issn={1476-4687},
doi={10.1038/s41586-023-06481-y},
url={https://doi.org/10.1038/s41586-023-06481-y}
}

@article{Wu_Puri_Thompson_2022_Nature_erasure,
  title={Erasure conversion for fault-tolerant quantum computing in alkaline earth Rydberg atom arrays},
  url={https://doi.org/10.1038/s41467-022-32094-6},
  author={Wu, Yue and Kolkowitz, Shimon and Puri, Shruti and Thompson, Jeff D},
  journal={Nature communications},
  volume={13},
  number={1},
  pages={4657},
  year={2022},
  publisher={Nature Publishing Group UK London}
}

@article{Cong_Lukin_QEC_Rydberg_PRX_2022,
  title = {Hardware-Efficient, Fault-Tolerant Quantum Computation with Rydberg Atoms},
  author = {Cong, Iris and Levine, Harry and Keesling, Alexander and Bluvstein, Dolev and Wang, Sheng-Tao and Lukin, Mikhail D.},
  journal = {Phys. Rev. X},
  volume = {12},
  issue = {2},
  pages = {021049},
  numpages = {31},
  year = {2022},
  month = {Jun},
  publisher = {American Physical Society},
  doi = {10.1103/PhysRevX.12.021049},
  url = {https://link.aps.org/doi/10.1103/PhysRevX.12.021049}
}

@incollection{preskill1998fault,
  title={Fault-tolerant quantum computation},
  author={Preskill, John},
  booktitle={Introduction to quantum computation and information},
  pages={213--269},
  year={1998},
  publisher={World Scientific},
  doi = {https://doi.org/10.1142/3724},
  url={https://doi.org/10.48550/arXiv.quant-ph/9712048}
}

@phdthesis{gottesman1997stabilizer,
  title={Stabilizer codes and quantum error correction},
  author={Gottesman, Daniel},
  year={1997},
  school={California Institute of Technology},
  doi = {
https://doi.org/10.48550/arXiv.quant-ph/9705052},
  url = {https://thesis.library.caltech.edu/2900/2/THESIS.pdf}
}

@Article{ma2023high,
author={Ma, Shuo
and Liu, Genyue
and Peng, Pai
and Zhang, Bichen
and Jandura, Sven
and Claes, Jahan
and Burgers, Alex P.
and Pupillo, Guido
and Puri, Shruti
and Thompson, Jeff D.},
title={High-fidelity gates and mid-circuit erasure conversion in an atomic qubit},
journal={Nature},
year={2023},
month={Oct},
day={01},
volume={622},
number={7982},
pages={279-284},
issn={1476-4687},
doi={10.1038/s41586-023-06438-1},
url={https://doi.org/10.1038/s41586-023-06438-1}
}

@article{omanakuttan2024faulttolerant,
  title = {Fault-Tolerant Quantum Computation Using Large Spin-Cat Codes},
  author = {Omanakuttan, Sivaprasad and Buchemmavari, Vikas and Gross, Jonathan A. and Deutsch, Ivan H. and Marvian, Milad},
  journal = {PRX Quantum},
  volume = {5},
  issue = {2},
  pages = {020355},
  numpages = {30},
  year = {2024},
  month = {Jun},
  publisher = {American Physical Society},
  doi = {10.1103/PRXQuantum.5.020355},
  url = {https://link.aps.org/doi/10.1103/PRXQuantum.5.020355}
}

@article{Hayes_Quantinuum_repumping_PRL_2020,
  title = {Eliminating Leakage Errors in Hyperfine Qubits},
  author = {Hayes, D. and Stack, D. and Bjork, B. and Potter, A. C. and Baldwin, C. H. and Stutz, R. P.},
  journal = {Phys. Rev. Lett.},
  volume = {124},
  issue = {17},
  pages = {170501},
  numpages = {5},
  year = {2020},
  month = {Apr},
  publisher = {American Physical Society},
  doi = {10.1103/PhysRevLett.124.170501},
  url = {https://link.aps.org/doi/10.1103/PhysRevLett.124.170501}
}

@Article{Scholl2023,
author={Scholl, Pascal
and Shaw, Adam L.
and Tsai, Richard Bing-Shiun
and Finkelstein, Ran
and Choi, Joonhee
and Endres, Manuel},
title={Erasure conversion in a high-fidelity Rydberg quantum simulator},
journal={Nature},
year={2023},
month={Oct},
day={01},
volume={622},
number={7982},
pages={273-278},
issn={1476-4687},
doi={10.1038/s41586-023-06516-4},
url={https://doi.org/10.1038/s41586-023-06516-4}
}

@article{Omanakuttan_Deutsch_10_level_Sr_PRAletters_2021,
  title = {Quantum optimal control of ten-level nuclear spin qudits in $^{87}\mathrm{Sr}$},
  author = {Omanakuttan, Sivaprasad and Mitra, Anupam and Martin, Michael J. and Deutsch, Ivan H.},
  journal = {Phys. Rev. A},
  volume = {104},
  issue = {6},
  pages = {L060401},
  numpages = {6},
  year = {2021},
  month = {Dec},
  publisher = {American Physical Society},
  doi = {10.1103/PhysRevA.104.L060401},
  url = {https://link.aps.org/doi/10.1103/PhysRevA.104.L060401}
}

@article{Gross_PRL_2021_spin_code_QEC,
  title = {Designing Codes around Interactions: The Case of a Spin},
  author = {Gross, Jonathan A.},
  journal = {Phys. Rev. Lett.},
  volume = {127},
  issue = {1},
  pages = {010504},
  numpages = {6},
  year = {2021},
  month = {Jul},
  publisher = {American Physical Society},
  doi = {10.1103/PhysRevLett.127.010504},
  url = {https://link.aps.org/doi/10.1103/PhysRevLett.127.010504}
}

@article{DeBry2026,
  title = {Error correction of a logical qubit encoded in a single atomic ion},
  volume = {22},
  ISSN = {1745-2481},
  url = {http://dx.doi.org/10.1038/s41567-026-03315-2},
  DOI = {10.1038/s41567-026-03315-2},
  number = {9},
  journal = {Nature Physics},
  publisher = {Springer Science and Business Media LLC},
  author = {DeBry,  Kyle and Meister,  Nadine and Valdes Martinez,  Agustin and Bruzewicz,  Colin D. and Shi,  Xiaoyang and Reens,  David and McConnell,  Robert and Chuang,  Isaac L. and Chiaverini,  John},
  year = {2026},
  month = Jul,
  pages = {1446–1452}
}

@article{Puri_cat_PRX_2019_Girvin,
  title = {Stabilized Cat in a Driven Nonlinear Cavity: A Fault-Tolerant Error Syndrome Detector},
  author = {Puri, Shruti and Grimm, Alexander and Campagne-Ibarcq, Philippe and Eickbusch, Alec and Noh, Kyungjoo and Roberts, Gabrielle and Jiang, Liang and Mirrahimi, Mazyar and Devoret, Michel H. and Girvin, S. M.},
  journal = {Phys. Rev. X},
  volume = {9},
  issue = {4},
  pages = {041009},
  numpages = {29},
  year = {2019},
  month = {Oct},
  publisher = {American Physical Society},
  doi = {10.1103/PhysRevX.9.041009},
  url = {https://link.aps.org/doi/10.1103/PhysRevX.9.041009}
}

@article{Barton2000,
  title = {Measurement of the lifetime of the $3d{}^{2}{D}_{5/2}$ state in ${}^{40}\mathrm{Ca}^{+}$},
  author = {Barton, P. A. and Donald, C. J. S. and Lucas, D. M. and Stevens, D. A. and Steane, A. M. and Stacey, D. N.},
  journal = {Phys. Rev. A},
  volume = {62},
  issue = {3},
  pages = {032503},
  numpages = {10},
  year = {2000},
  month = {Aug},
  publisher = {American Physical Society},
  doi = {10.1103/PhysRevA.62.032503},
  url = {https://link.aps.org/doi/10.1103/PhysRevA.62.032503}
}

@article{shi2025long,
  title={Long-lived metastable-qubit memory},
  author={Shi, Xiaoyang and Sinanan-Singh, Jasmine and DeBry, Kyle and Todaro, Susanna L and Chuang, Isaac L and Chiaverini, John},
  journal={Physical Review A},
  volume={111},
  number={2},
  pages={L020601},
  year={2025},
  publisher={APS}
}

@article{Inlek2014,
  title = {Quantum gates with phase stability over space and time},
  author = {Inlek, I. V. and Vittorini, G. and Hucul, D. and Crocker, C. and Monroe, C.},
  journal = {Phys. Rev. A},
  volume = {90},
  issue = {4},
  pages = {042316},
  numpages = {8},
  year = {2014},
  month = {Oct},
  publisher = {American Physical Society},
  doi = {10.1103/PhysRevA.90.042316},
  url = {https://link.aps.org/doi/10.1103/PhysRevA.90.042316}
}

@article{Hffner2005,
  title = {Scalable multiparticle entanglement of trapped ions},
  volume = {438},
  ISSN = {1476-4687},
  url = {http://dx.doi.org/10.1038/nature04279},
  DOI = {10.1038/nature04279},
  number = {7068},
  journal = {Nature},
  publisher = {Springer Science and Business Media LLC},
  author = {H\"{a}ffner,  H. and H\"{a}nsel,  W. and Roos,  C. F. and Benhelm,  J. and Chek-al-kar,  D. and Chwalla,  M. and K\"{o}rber,  T. and Rapol,  U. D. and Riebe,  M. and Schmidt,  P. O. and Becher,  C. and G\"{u}hne,  O. and D\"{u}r,  W. and Blatt,  R.},
  year = {2005},
  month = dec,
  pages = {643–646}
}

@article{Meir2020,
  title = {Combining experiments and relativistic theory for establishing accurate radiative quantities in atoms: The lifetime of the ${}^{2}\mathrm{P}{}_{3/2}$ state in $^{40}\mathrm{Ca}^{+}$},
  author = {Meir, Ziv and Sinhal, Mudit and Safronova, Marianna S. and Willitsch, Stefan},
  journal = {Phys. Rev. A},
  volume = {101},
  issue = {1},
  pages = {012509},
  numpages = {12},
  year = {2020},
  month = {Jan},
  publisher = {American Physical Society},
  doi = {10.1103/PhysRevA.101.012509},
  url = {https://link.aps.org/doi/10.1103/PhysRevA.101.012509}
}

@article{gerritsma2008precision,
  title={Precision measurement of the branching fractions of the 4p 2P3/2 decay of Ca II},
  author={Gerritsma, R and Kirchmair, G and Z{\"a}hringer, F and Benhelm, J and Blatt, R and Roos, CF},
  journal={The European Physical Journal D},
  volume={50},
  number={1},
  pages={13--19},
  year={2008},
  publisher={Springer}
}

@article{quinn2026high,
  title={High-fidelity entanglement of metastable trapped-ion qubits with integrated erasure conversion},
  author={Quinn, A and Gregory, GJ and Moore, ID and Brudney, S and Metzner, J and Ritchie, ER and O'Reilly, J and Wineland, DJ and Allcock, DTC},
  journal={Physical Review A},
  volume={113},
  number={4},
  pages={L040601},
  year={2026},
  publisher={APS}
}

@article{kang2023quantum,
  title={Quantum error correction with metastable states of trapped ions using erasure conversion},
  author={Kang, Mingyu and Campbell, Wesley C and Brown, Kenneth R},
  journal={PRX Quantum},
  volume={4},
  number={2},
  pages={020358},
  year={2023},
  publisher={APS}
}

@article{li2022active,
  title={Active cancellation of servo-induced noise on stabilized lasers via feedforward},
  author={Li, Lintao and Huie, William and Chen, Neville and DeMarco, Brian and Covey, Jacob P},
  journal={Physical Review Applied},
  volume={18},
  number={6},
  pages={064005},
  year={2022},
  publisher={APS}
}

@article{levine2018high,
  title={High-fidelity control and entanglement of Rydberg-atom qubits},
  author={Levine, Harry and Keesling, Alexander and Omran, Ahmed and Bernien, Hannes and Schwartz, Sylvain and Zibrov, Alexander S and Endres, Manuel and Greiner, Markus and Vuleti{\'c}, Vladan and Lukin, Mikhail D},
  journal={Physical review letters},
  volume={121},
  number={12},
  pages={123603},
  year={2018},
  publisher={APS}
}

@article{campbell2020certified,
  title={Certified quantum gates},
  author={Campbell, Wesley C},
  journal={Physical Review A},
  volume={102},
  number={2},
  pages={022426},
  year={2020},
  publisher={APS}
}

@article{Li2026,
  title = {Beating the break-even point with autonomous quantum error correction},
  ISSN = {1745-2481},
  url = {http://dx.doi.org/10.1038/s41567-026-03486-y},
  DOI = {10.1038/s41567-026-03486-y},
  journal = {Nature Physics},
  publisher = {Springer Science and Business Media LLC},
  author = {Li,  Yi and Mei,  Qingyuan and Jie,  Qing-Xuan and Cai,  Weizhou and Li,  Yue and Liu,  Zhiyuan and Chen,  Zi-Jie and Xie,  Zihan and Cheng,  Xu and Zhao,  Xingyu and Luo,  Zhenghao and Zhang,  Mengxiang and Zou,  Xu-Bo and Zou,  Chang-Ling and Lin,  Yiheng and Du,  Jiangfeng},
  year = {2026},
  month = Oct 
}

@article{jain2024absorption,
  title={Absorption-emission codes for atomic and molecular quantum information platforms},
  author={Jain, Shubham P and Hudson, Eric R and Campbell, Wesley C and Albert, Victor V},
  journal={Physical Review Letters},
  volume={133},
  number={26},
  pages={260601},
  year={2024},
  publisher={APS}
}

@article{crain2019high,
title={{High-speed low-crosstalk detection of a $^{171}$Yb$^+$ qubit using superconducting nanowire single photon detectors}},
  author={Crain, S. and Cahall, C. and Vrijsen, G. and Wollman, E. E. and Shaw, M. D. and Verma, V. B. and Nam, S. W. and Kim, J. },
  journal={Commun. Phys.},
  volume={2},
  number={1},
  pages={97},
  year={2019},
  publisher={Nature Publishing Group UK London}
}

@article{myerson2008high,
  title={High-fidelity readout of trapped-ion qubits},
  author={Myerson, A. H. and Szwer, D. J. and Webster, S. C. and Allcock, D. T. C. and Curtis, M. J. and Imreh, G.  and Sherman, J. A. and Stacey, D. N. and Steane, A. M.  and Lucas, D. M. },
  journal={Phys. Rev. Lett.},
  volume={100},
  number={20},
  pages={200502},
  year={2008},
  publisher={APS}
}

@misc{sotirova2024high,
      title={High-fidelity heralded quantum state preparation and measurement}, 
      author={A. S. Sotirova and J. D. Leppard and A. Vazquez-Brennan and S. M. Decoppet and F. Pokorny and M. Malinowski and C. J. Ballance},
      year={2024},
      eprint={2409.05805},
      archivePrefix={arXiv},
      url={https://arxiv.org/abs/2409.05805}, 
}

@article{Gaebler2016,
  title = {High-Fidelity Universal Gate Set for ${^{9}\mathrm{Be}}^{+}$ Ion Qubits},
  author = {Gaebler, J. P. and Tan, T. R. and Lin, Y. and Wan, Y. and Bowler, R. and Keith, A. C. and Glancy, S. and Coakley, K. and Knill, E. and Leibfried, D. and Wineland, D. J.},
  journal = {Phys. Rev. Lett.},
  volume = {117},
  issue = {6},
  pages = {060505},
  numpages = {5},
  year = {2016},
  month = {Aug},
  publisher = {American Physical Society},
  doi = {10.1103/PhysRevLett.117.060505},
  url = {https://link.aps.org/doi/10.1103/PhysRevLett.117.060505}
}

@article{ballance2016,
  title = {High-Fidelity Quantum Logic Gates Using Trapped-Ion Hyperfine Qubits},
  author = {Ballance, C. J. and Harty, T. P. and Linke, N. M. and Sepiol, M. A. and Lucas, D. M.},
  journal = {Phys. Rev. Lett.},
  volume = {117},
  issue = {6},
  pages = {060504},
  numpages = {6},
  year = {2016},
  month = {Aug},
  publisher = {American Physical Society},
  doi = {10.1103/PhysRevLett.117.060504},
  url = {https://link.aps.org/doi/10.1103/PhysRevLett.117.060504}
}

@article{Leibfried2003,
 title={Experimental demonstration of a robust, high-fidelity geometric two ion-qubit phase gate}, url={https://www.nature.com/articles/nature01492}, journal={Nature}, publisher={Nature Publishing Group}, author={Leibfried, D. and DeMarco, B. and Meyer, V. and Lucas, D. and Barrett, M. and Britton, J. and Itano, W. M. and Jelenković, B. and Langer, C. and Rosenband, T. and D. J. Wineland},
 year={2003},
 volume = {422},
 pages = {412-415}
 }

@article{ozeri2007errors,
  title={Errors in trapped-ion quantum gates due to spontaneous photon scattering},
  author={Ozeri, Roee and Itano, Wayne M and Blakestad, RB and Britton, J and Chiaverini, J and Jost, John D and Langer, C and Leibfried, D and Reichle, Rainer and Seidelin, Signe and others},
  journal={Physical Review A—Atomic, Molecular, and Optical Physics},
  volume={75},
  number={4},
  pages={042329},
  year={2007},
  publisher={APS}
}

@article{sahay2023high,
  title={High-threshold codes for neutral-atom qubits with biased erasure errors},
  author={Sahay, Kaavya and Jin, Junlan and Claes, Jahan and Thompson, Jeff D and Puri, Shruti},
  journal={Physical Review X},
  volume={13},
  number={4},
  pages={041013},
  year={2023},
  publisher={APS}
}

@article{curtright2014compact,
  title={A compact formula for rotations as spin matrix polynomials},
  author={Curtright, Thomas L and Fairlie, David B and Zachos, Cosmas K and others},
  journal={SIGMA. Symmetry, Integrability and Geometry: Methods and Applications},
  volume={10},
  pages={084},
  year={2014},
  publisher={SIGMA. Symmetry, Integrability and Geometry: Methods and Applications}
}

@article{saner2023breaking,
  title={Breaking the entangling gate speed limit for trapped-ion qubits using a phase-stable standing wave},
  author={Saner, S and B{\u{a}}z{\u{a}}van, O and Minder, M and Drmota, P and Webb, DJ and Araneda, G and Srinivas, R and Lucas, DM and Ballance, CJ},
  journal={Physical Review Letters},
  volume={131},
  number={22},
  pages={220601},
  year={2023},
  publisher={APS}
}

@article{gregory2026four,
  title={Four-and six-photon stimulated Raman transitions for coherent qubit and qudit operations},
  author={Gregory, Gabriel J and Ritchie, Evan R and Quinn, Alex and Brudney, Sean and Wineland, David J and Allcock, David TC and O'Reilly, Jameson},
  journal={arXiv preprint arXiv:2602.18567},
  year={2026}
}

@article{Rasmusson2024,
doi = {10.1088/1361-6455/ad838a},
url = {https://dx.doi.org/10.1088/1361-6455/ad838a},
year = {2024},
month = {oct},
publisher = {IOP Publishing},
volume = {57},
number = {22},
pages = {225002},
author = {Rasmusson, A J and Jung, Ilyoung and Schroer, Frank G and Kyprianidis, Antonis and Richerme, Philip},
title = {Measurement-induced heating of a trapped ion},
journal = {Journal of Physics B: Atomic, Molecular and Optical Physics}
}

@article{coherenceImprovement,
author = {Ruster, Thomas and Schmiegelow, Christian and Kaufmann, Henning and Warschburger, Claudia and Schmidt-Kaler, Ferdinand and Poschinger, Ulrich},
year = {2016},
month = {06},
pages = {},
title = {A long-lived Zeeman trapped-ion qubit},
volume = {122},
journal = {Applied Physics B},
doi = {10.1007/s00340-016-6527-4}
}

@article{yang2025minute,
  title={Minute-scale Schr{\"o}dinger-cat state of spin-5/2 atoms},
  author={Yang, YA and Luo, W-T and Zhang, J-L and Wang, S-Z and Zou, Chang-Ling and Xia, T and Lu, Z-T},
  journal={Nature Photonics},
  volume={19},
  number={1},
  pages={89--94},
  year={2025},
  publisher={Nature Publishing Group UK London}
}

@article{gilbreth2026yttrium,
  title={Yttrium ion as a platform for quantum information processing},
  author={Gilbreth, Christopher N and Filin, Dmytro and Safronova, Marianna S and Lao, Guanming and Hudson, Eric R},
  journal={arXiv preprint arXiv:2604.16274},
  year={2026}
}

@article{xu20253d,
  title={3D-printed micro ion trap technology for quantum information applications},
  author={Xu, Shuqi and Xia, Xiaoxing and Yu, Qian and Parakh, Abhinav and Khan, Sumanta and Megidish, Eli and You, Bingran and Hemmerling, Boerge and Jayich, Andrew and Beck, Kristin and others},
  journal={Nature},
  volume={645},
  number={8080},
  pages={362--368},
  year={2025},
  publisher={Nature Publishing Group UK London}
}

@misc{Quinn3d,
  doi = {10.48550/ARXIV.2205.15892},
  url = {https://arxiv.org/abs/2205.15892},
  author = {Quinn,  A. and Brown,  M. and Gardner,  T. J. and Allcock,  D. T. C.},
  title = {Geometries and fabrication methods for 3D printing ion traps},
  publisher = {arXiv},
  year = {2022},
  copyright = {arXiv.org perpetual,  non-exclusive license}
}

@article{chow2024circuit,
  title={Circuit-based leakage-to-erasure conversion in a neutral-atom quantum processor},
  author={Chow, Matthew NH and Buchemmavari, Vikas and Omanakuttan, Sivaprasad and Little, Bethany J and Pandey, Saurabh and Deutsch, Ivan H and Jau, Yuan-Yu},
  journal={PRX Quantum},
  volume={5},
  number={4},
  pages={040343},
  year={2024},
  publisher={APS}
}

@article{koottandavida2024erasure,
  title={Erasure detection of a dual-rail qubit encoded in a double-post superconducting cavity},
  author={Koottandavida, Akshay and Tsioutsios, Ioannis and Kargioti, Aikaterini and Smith, Cassady R and Joshi, Vidul R and Dai, Wei and Teoh, James D and Curtis, Jacob C and Frunzio, Luigi and Schoelkopf, Robert J and others},
  journal={Physical Review Letters},
  volume={132},
  number={18},
  pages={180601},
  year={2024},
  publisher={APS}
}

@article{levine2024demonstrating,
  title={Demonstrating a long-coherence dual-rail erasure qubit using tunable transmons},
  author={Levine, Harry and Haim, Arbel and Hung, Jimmy SC and Alidoust, Nasser and Kalaee, Mahmoud and DeLorenzo, Laura and Wollack, E Alex and Arrangoiz-Arriola, Patricio and Khalajhedayati, Amirhossein and Sanil, Rohan and others},
  journal={Physical Review X},
  volume={14},
  number={1},
  pages={011051},
  year={2024},
  publisher={APS}
}

@article{chang2025surface,
  title={Surface code with imperfect erasure checks},
  author={Chang, Kathleen and Singh, Shraddha and Claes, Jahan and Sahay, Kaavya and Teoh, James and Puri, Shruti},
  journal={PRX Quantum},
  volume={6},
  number={4},
  pages={040355},
  year={2025},
  publisher={APS}
}

@article{hung2026fast,
  title={Fast, High-Fidelity Erasure Detection of Dual-Rail Qubits with Symmetrically Coupled Readout},
  author={Hung, Jimmy Shih-Chun and Haim, Arbel and Raha, Mouktik and Kim, Gihwan and Huang, Ziwen and Chou, Ming-Han and D'Ewart, Mitch and Davis, Erik and Mishra, Anurag and Arriola, Patricio Arrangoiz and others},
  journal={arXiv preprint arXiv:2604.16292},
  year={2026}
}

@article{yang2022realizing,
  title={Realizing coherently convertible dual-type qubits with the same ion species},
  author={Yang, H-X and Ma, J-Y and Wu, Y-K and Wang, Ye and Cao, M-M and Guo, W-X and Huang, Y-Y and Feng, Lu and Zhou, Z-C and Duan, L-M},
  journal={Nature Physics},
  volume={18},
  number={9},
  pages={1058--1061},
  year={2022},
  publisher={Nature Publishing Group UK London}
}

@article{pecorari2025quantum,
  title={Quantum low-density parity-check codes for erasure-biased atomic quantum processors},
  author={Pecorari, Laura and Pupillo, Guido},
  journal={Physical Review A},
  volume={112},
  number={5},
  pages={052417},
  year={2025},
  publisher={APS}
}

@article{grassl1997codes,
  title={Codes for the quantum erasure channel},
  author={Grassl, Markus and Beth, Th and Pellizzari, Thomas},
  journal={Physical Review A},
  volume={56},
  number={1},
  pages={33},
  year={1997},
  publisher={APS}
}

@article{BonillaAtaides2021,
  title = {The XZZX surface code},
  volume = {12},
  ISSN = {2041-1723},
  url = {http://dx.doi.org/10.1038/s41467-021-22274-1},
  DOI = {10.1038/s41467-021-22274-1},
  number = {1},
  journal = {Nature Communications},
  publisher = {Springer Science and Business Media LLC},
  author = {Bonilla Ataides,  J. Pablo and Tuckett,  David K. and Bartlett,  Stephen D. and Flammia,  Steven T. and Brown,  Benjamin J.},
  year = {2021},
  month = Apr 
}

@article{Aliferis_biasCZ,
  title = {Fault-tolerant quantum computation against biased noise},
  author = {Aliferis, Panos and Preskill, John},
  journal = {Phys. Rev. A},
  volume = {78},
  issue = {5},
  pages = {052331},
  numpages = {9},
  year = {2008},
  month = {Nov},
  publisher = {American Physical Society},
  doi = {10.1103/PhysRevA.78.052331},
  url = {https://link.aps.org/doi/10.1103/PhysRevA.78.052331}
}

@article{brooks2013,
  title = {Fault-tolerant quantum computation with asymmetric Bacon-Shor codes},
  author = {Brooks, Peter and Preskill, John},
  journal = {Phys. Rev. A},
  volume = {87},
  issue = {3},
  pages = {032310},
  numpages = {16},
  year = {2013},
  month = {Mar},
  publisher = {American Physical Society},
  doi = {10.1103/PhysRevA.87.032310},
  url = {https://link.aps.org/doi/10.1103/PhysRevA.87.032310}
}

@misc{vuillot2026quantumnondemolitionmeasurementspractical,
      title={Quantum non-demolition measurements as a practical primitive for fault-tolerant computation against biased noise}, 
      author={Christophe Vuillot and Diego Ruiz and Jérémie Guillaud and Mazyar Mirrahimi},
      year={2026},
      eprint={2605.24262},
      archivePrefix={arXiv},
      primaryClass={quant-ph},
      url={https://arxiv.org/abs/2605.24262}, 
}

@article{Puri2020,
  title = {Bias-preserving gates with stabilized cat qubits},
  volume = {6},
  ISSN = {2375-2548},
  url = {http://dx.doi.org/10.1126/sciadv.aay5901},
  DOI = {10.1126/sciadv.aay5901},
  number = {34},
  journal = {Science Advances},
  publisher = {American Association for the Advancement of Science (AAAS)},
  author = {Puri,  Shruti and St-Jean,  Lucas and Gross,  Jonathan A. and Grimm,  Alexander and Frattini,  Nicholas E. and Iyer,  Pavithran S. and Krishna,  Anirudh and Touzard,  Steven and Jiang,  Liang and Blais,  Alexandre and Flammia,  Steven T. and Girvin,  S. M.},
  year = {2020},
  month = Aug 
}

@article{tuckett2018,
  title = {Ultrahigh Error Threshold for Surface Codes with Biased Noise},
  author = {Tuckett, David K. and Bartlett, Stephen D. and Flammia, Steven T.},
  journal = {Phys. Rev. Lett.},
  volume = {120},
  issue = {5},
  pages = {050505},
  numpages = {5},
  year = {2018},
  month = {Jan},
  publisher = {American Physical Society},
  doi = {10.1103/PhysRevLett.120.050505},
  url = {https://link.aps.org/doi/10.1103/PhysRevLett.120.050505}
}

@article{guillaud2019,
  title = {Repetition Cat Qubits for Fault-Tolerant Quantum Computation},
  author = {Guillaud, J\'er\'emie and Mirrahimi, Mazyar},
  journal = {Phys. Rev. X},
  volume = {9},
  issue = {4},
  pages = {041053},
  numpages = {23},
  year = {2019},
  month = {Dec},
  publisher = {American Physical Society},
  doi = {10.1103/PhysRevX.9.041053},
  url = {https://link.aps.org/doi/10.1103/PhysRevX.9.041053}
}

@article{chamberland2022,
  title = {Building a Fault-Tolerant Quantum Computer Using Concatenated Cat Codes},
  author = {Chamberland, Christopher and Noh, Kyungjoo and Arrangoiz-Arriola, Patricio and Campbell, Earl T. and Hann, Connor T. and Iverson, Joseph and Putterman, Harald and Bohdanowicz, Thomas C. and Flammia, Steven T. and Keller, Andrew and Refael, Gil and Preskill, John and Jiang, Liang and Safavi-Naeini, Amir H. and Painter, Oskar and Brand\~ao, Fernando G.S.L.},
  journal = {PRX Quantum},
  volume = {3},
  issue = {1},
  pages = {010329},
  numpages = {117},
  year = {2022},
  month = {Feb},
  publisher = {American Physical Society},
  doi = {10.1103/PRXQuantum.3.010329},
  url = {https://link.aps.org/doi/10.1103/PRXQuantum.3.010329}
}

@article{norris2012,
  title = {Enhanced Squeezing of a Collective Spin via Control of Its Qudit Subsystems},
  author = {Norris, Leigh M. and Trail, Collin M. and Jessen, Poul S. and Deutsch, Ivan H.},
  journal = {Phys. Rev. Lett.},
  volume = {109},
  issue = {17},
  pages = {173603},
  numpages = {5},
  year = {2012},
  month = {Oct},
  publisher = {American Physical Society},
  doi = {10.1103/PhysRevLett.109.173603},
  url = {https://link.aps.org/doi/10.1103/PhysRevLett.109.173603}
}

@article{Mehta2026,
  title = {An entangling gate for dual-rail erasure qubits},
  volume = {656},
  ISSN = {1476-4687},
  url = {http://dx.doi.org/10.1038/s41586-026-10822-y},
  DOI = {10.1038/s41586-026-10822-y},
  number = {8126},
  journal = {Nature},
  publisher = {Springer Science and Business Media LLC},
  author = {Mehta,  Nitish and Teoh,  James D. and Noh,  Taewan and Agrawal,  Ankur and Anderson,  Amos and Birdsall,  Beau and Brahmbhatt,  Avadh and Byrd,  Winfred and Cabrera,  Anthony and Cacioppo,  Marc and Carroll,  Leo and Chen,  Jonathan and Chien,  Tzu-Chiao and Chamberlin,  Richard A. and Curtis,  Jacob C. and Danso,  Doreen and Desigan,  Sanjana Renganatha and D’Acounto,  Francesco and Elfeky,  Bassel Heiba and Farzaneh,  S. M. and Foley,  Chase and Gudlewski,  Benjamin and Hastings,  Hannah and Johnson,  Robert and Khedkar,  Nishaad and Keen,  Trevor and Kumar,  Anup and Kurter,  Cihan and Krawczuk,  Kamila and Langstengel,  Eric and Li,  Richard D. and Liu,  Gangqiang and Lu,  Hanyi and Lu,  Pinlei and Mastalli-Kelly,  Luke and Maines,  Adam and Maxwell,  Michael and McCarrick,  Heather and Mirzaei,  Mona and Narla,  Anirudh and Rashad,  Omar and Reikes,  Erik and Rahman,  Mizanur and Primiani,  Rurik and Schwaller,  Michael and Sabbah,  Ali and Shemma,  Tali and Shi,  Ruby A. and Satapathy,  Sitakanta and Stolpe,  Dean and Strenczewilk,  Jonathan and Szperka,  Doug and Sze,  Iu-Wei and Sweeney,  David and Tikkireddi,  Preetham and Tsung,  Chin-Lun and Vet Sam,  Daren and Weiss,  Daniel K. and Yang,  Zhibo and Yu,  Liuqi and Zhang,  Teng and Boireau,  Olivier and Horton,  Stephen and Weinberg,  Sean and Aumentado,  José and Cord,  Bryan and Lei,  Chan U. and Yuan,  Joseph O. and Mundhada,  Shantanu O. and Chou,  Kevin S. and Moseley,  S. Harvey and Schoelkopf,  Robert J.},
  year = {2026},
  month = Aug,
  pages = {47–53}
}

@article{Shor1995,
  title = {Scheme for reducing decoherence in quantum computer memory},
  volume = {52},
  ISSN = {1094-1622},
  url = {http://dx.doi.org/10.1103/PhysRevA.52.R2493},
  DOI = {10.1103/physreva.52.r2493},
  number = {4},
  journal = {Physical Review A},
  publisher = {American Physical Society (APS)},
  author = {Shor,  Peter W.},
  year = {1995},
  month = Oct,
  pages = {R2493–R2496}
}

@article{Steane1996,
  volume = {452},
  author = {Steane, Andrew},
  ISSN = {1471-2946},
  url = {http://dx.doi.org/10.1098/rspa.1996.0136},
  DOI = {10.1098/rspa.1996.0136},
  number = {1954},
  journal = {Proceedings of the Royal Society of London. Series A: Mathematical,  Physical and Engineering Sciences},
  publisher = {The Royal Society},
  year = {1996},
  month = Nov,
  pages = {2551–2577}
}

@article{Kitaev1997,
  title = {Quantum computations: algorithms and error correction},
  volume = {52},
  ISSN = {1468-4829},
  url = {http://dx.doi.org/10.1070/RM1997v052n06ABEH002155},
  DOI = {10.1070/rm1997v052n06abeh002155},
  number = {6},
  journal = {Russian Mathematical Surveys},
  publisher = {Steklov Mathematical Institute},
  author = {Kitaev,  A Yu},
  year = {1997},
  month = Dec,
  pages = {1191–1249}
}

@article{Reiher2017,
  title = {Elucidating reaction mechanisms on quantum computers},
  volume = {114},
  ISSN = {1091-6490},
  url = {http://dx.doi.org/10.1073/pnas.1619152114},
  DOI = {10.1073/pnas.1619152114},
  number = {29},
  journal = {Proceedings of the National Academy of Sciences},
  publisher = {National Academy of Sciences},
  author = {Reiher,  Markus and Wiebe,  Nathan and Svore,  Krysta M. and Wecker,  Dave and Troyer,  Matthias},
  year = {2017},
  month = Jul,
  pages = {7555–7560}
}

@misc{Gidney2025,
  doi = {10.48550/ARXIV.2505.15917},
  url = {https://arxiv.org/abs/2505.15917},
  author = {Gidney,  Craig},
  title = {How to factor 2048 bit RSA integers with less than a million noisy qubits},
  publisher = {arXiv},
  year = {2025},
  copyright = {Creative Commons Attribution 4.0 International}
}

@article{Flhmann2019,
  title = {Encoding a qubit in a trapped-ion mechanical oscillator},
  volume = {566},
  ISSN = {1476-4687},
  url = {http://dx.doi.org/10.1038/s41586-019-0960-6},
  DOI = {10.1038/s41586-019-0960-6},
  number = {7745},
  journal = {Nature},
  publisher = {Springer Science and Business Media LLC},
  author = {Fl\"{u}hmann,  C. and Nguyen,  T. L. and Marinelli,  M. and Negnevitsky,  V. and Mehta,  K. and Home,  J. P.},
  year = {2019},
  month = Feb,
  pages = {513–517}
}

@article{Matsos2025,
  title = {Universal quantum gate set for Gottesman–Kitaev–Preskill logical qubits},
  volume = {21},
  ISSN = {1745-2481},
  url = {http://dx.doi.org/10.1038/s41567-025-03002-8},
  DOI = {10.1038/s41567-025-03002-8},
  number = {10},
  journal = {Nature Physics},
  publisher = {Springer Science and Business Media LLC},
  author = {Matsos,  V. G. and Valahu,  C. H. and Millican,  M. J. and Navickas,  T. and Kolesnikow,  X. C. and Biercuk,  M. J. and Tan,  T. R.},
  year = {2025},
  month = Aug,
  pages = {1664–1669}
}

@article{CampagneIbarcq2020,
  title = {Quantum error correction of a qubit encoded in grid states of an oscillator},
  volume = {584},
  ISSN = {1476-4687},
  url = {http://dx.doi.org/10.1038/s41586-020-2603-3},
  DOI = {10.1038/s41586-020-2603-3},
  number = {7821},
  journal = {Nature},
  publisher = {Springer Science and Business Media LLC},
  author = {Campagne-Ibarcq,  P. and Eickbusch,  A. and Touzard,  S. and Zalys-Geller,  E. and Frattini,  N. E. and Sivak,  V. V. and Reinhold,  P. and Puri,  S. and Shankar,  S. and Schoelkopf,  R. J. and Frunzio,  L. and Mirrahimi,  M. and Devoret,  M. H.},
  year = {2020},
  month = Aug,
  pages = {368–372}
}

@article{Brock2025,
  title = {Quantum error correction of qudits beyond break-even},
  volume = {641},
  ISSN = {1476-4687},
  url = {http://dx.doi.org/10.1038/s41586-025-08899-y},
  DOI = {10.1038/s41586-025-08899-y},
  number = {8063},
  journal = {Nature},
  publisher = {Springer Science and Business Media LLC},
  author = {Brock,  Benjamin L. and Singh,  Shraddha and Eickbusch,  Alec and Sivak,  Volodymyr V. and Ding,  Andy Z. and Frunzio,  Luigi and Girvin,  Steven M. and Devoret,  Michel H.},
  year = {2025},
  month = May,
  pages = {612–618}
}

@article{Rglade2024,
  title = {Quantum control of a cat qubit with bit-flip times exceeding ten seconds},
  volume = {629},
  ISSN = {1476-4687},
  url = {http://dx.doi.org/10.1038/s41586-024-07294-3},
  DOI = {10.1038/s41586-024-07294-3},
  number = {8013},
  journal = {Nature},
  publisher = {Springer Science and Business Media LLC},
  author = {Réglade,  U. and Bocquet,  A. and Gautier,  R. and Cohen,  J. and Marquet,  A. and Albertinale,  E. and Pankratova,  N. and Hallén,  M. and Rautschke,  F. and Sellem,  L.-A. and Rouchon,  P. and Sarlette,  A. and Mirrahimi,  M. and Campagne-Ibarcq,  P. and Lescanne,  R. and Jezouin,  S. and Leghtas,  Z.},
  year = {2024},
  month = May,
  pages = {778–783}
}

@article{Putterman2025,
  title = {Hardware-efficient quantum error correction via concatenated bosonic qubits},
  volume = {638},
  ISSN = {1476-4687},
  url = {http://dx.doi.org/10.1038/s41586-025-08642-7},
  DOI = {10.1038/s41586-025-08642-7},
  number = {8052},
  journal = {Nature},
  publisher = {Springer Science and Business Media LLC},
  author = {Putterman,  Harald and Noh,  Kyungjoo and Hann,  Connor T. and MacCabe,  Gregory S. and Aghaeimeibodi,  Shahriar and Patel,  Rishi N. and Lee,  Menyoung and Jones,  William M. and Moradinejad,  Hesam and Rodriguez,  Roberto and Mahuli,  Neha and Rose,  Jefferson and Owens,  John Clai and Levine,  Harry and Rosenfeld,  Emma and Reinhold,  Philip and Moncelsi,  Lorenzo and Alcid,  Joshua Ari and Alidoust,  Nasser and Arrangoiz-Arriola,  Patricio and Barnett,  James and Bienias,  Przemyslaw and Carson,  Hugh A. and Chen,  Cliff and Chen,  Li and Chinkezian,  Harutiun and Chisholm,  Eric M. and Chou,  Ming-Han and Clerk,  Aashish and Clifford,  Andrew and Cosmic,  R. and Curiel,  Ana Valdes and Davis,  Erik and DeLorenzo,  Laura and D’Ewart,  J. Mitchell and Diky,  Art and D’Souza,  Nathan and Dumitrescu,  Philipp T. and Eisenmann,  Shmuel and Elkhouly,  Essam and Evenbly,  Glen and Fang,  Michael T. and Fang,  Yawen and Fling,  Matthew J. and Fon,  Warren and Garcia,  Gabriel and Gorshkov,  Alexey V. and Grant,  Julia A. and Gray,  Mason J. and Grimberg,  Sebastian and Grimsmo,  Arne L. and Haim,  Arbel and Hand,  Justin and He,  Yuan and Hernandez,  Mike and Hover,  David and Hung,  Jimmy S. C. and Hunt,  Matthew and Iverson,  Joe and Jarrige,  Ignace and Jaskula,  Jean-Christophe and Jiang,  Liang and Kalaee,  Mahmoud and Karabalin,  Rassul and Karalekas,  Peter J. and Keller,  Andrew J. and Khalajhedayati,  Amirhossein and Kubica,  Aleksander and Lee,  Hanho and Leroux,  Catherine and Lieu,  Simon and Ly,  Victor and Madrigal,  Keven Villegas and Marcaud,  Guillaume and McCabe,  Gavin and Miles,  Cody and Milsted,  Ashley and Minguzzi,  Joaquin and Mishra,  Anurag and Mukherjee,  Biswaroop and Naghiloo,  Mahdi and Oblepias,  Eric and Ortuno,  Gerson and Pagdilao,  Jason and Pancotti,  Nicola and Panduro,  Ashley and Paquette,  JP and Park,  Minje and Peairs,  Gregory A. and Perello,  David and Peterson,  Eric C. and Ponte,  Sophia and Preskill,  John and Qiao,  Johnson and Refael,  Gil and Resnick,  Rachel and Retzker,  Alex and Reyna,  Omar A. and Runyan,  Marc and Ryan,  Colm A. and Sahmoud,  Abdulrahman and Sanchez,  Ernesto and Sanil,  Rohan and Sankar,  Krishanu and Sato,  Yuki and Scaffidi,  Thomas and Siavoshi,  Salome and Sivarajah,  Prasahnt and Skogland,  Trenton and Su,  Chun-Ju and Swenson,  Loren J. and Teo,  Stephanie M. and Tomada,  Astrid and Torlai,  Giacomo and Wollack,  E. Alex and Ye,  Yufeng and Zerrudo,  Jessica A. and Zhang,  Kailing and Brandão,  Fernando G. S. L. and Matheny,  Matthew H. and Painter,  Oskar},
  year = {2025},
  month = Feb,
  pages = {927–934}
}

@article{Sarovar2005,
  title = {Continuous quantum error correction by cooling},
  volume = {72},
  ISSN = {1094-1622},
  url = {http://dx.doi.org/10.1103/PhysRevA.72.012306},
  DOI = {10.1103/physreva.72.012306},
  number = {1},
  journal = {Physical Review A},
  publisher = {American Physical Society (APS)},
  author = {Sarovar,  Mohan and Milburn,  G. J.},
  year = {2005},
  month = Jul 
}

@article{Reiter2017,
  title = {Dissipative quantum error correction and application to quantum sensing with trapped ions},
  volume = {8},
  ISSN = {2041-1723},
  url = {http://dx.doi.org/10.1038/s41467-017-01895-5},
  DOI = {10.1038/s41467-017-01895-5},
  number = {1},
  journal = {Nature Communications},
  publisher = {Springer Science and Business Media LLC},
  author = {Reiter,  F. and Sørensen,  A. S. and Zoller,  P. and Muschik,  C. A.},
  year = {2017},
  month = Nov 
}

@article{Butt2025,
  title = {Measurement-free,  scalable,  and fault-tolerant universal quantum computing},
  volume = {11},
  ISSN = {2375-2548},
  url = {http://dx.doi.org/10.1126/sciadv.adv2590},
  DOI = {10.1126/sciadv.adv2590},
  number = {33},
  journal = {Science Advances},
  publisher = {American Association for the Advancement of Science (AAAS)},
  author = {Butt,  Friederike and Locher,  David F. and Brechtelsbauer,  Katharina and B\"{u}chler,  Hans Peter and M\"{u}ller,  Markus},
  year = {2025},
  month = Aug 
}

@article{Gertler2021,
  title = {Protecting a bosonic qubit with autonomous quantum error correction},
  volume = {590},
  ISSN = {1476-4687},
  url = {http://dx.doi.org/10.1038/s41586-021-03257-0},
  DOI = {10.1038/s41586-021-03257-0},
  number = {7845},
  journal = {Nature},
  publisher = {Springer Science and Business Media LLC},
  author = {Gertler,  Jeffrey M. and Baker,  Brian and Li,  Juliang and Shirol,  Shruti and Koch,  Jens and Wang,  Chen},
  year = {2021},
  month = Feb,
  pages = {243–248}
}

@article{LachanceQuirion2024,
  title = {Autonomous Quantum Error Correction of Gottesman-Kitaev-Preskill States},
  volume = {132},
  ISSN = {1079-7114},
  url = {http://dx.doi.org/10.1103/PhysRevLett.132.150607},
  DOI = {10.1103/physrevlett.132.150607},
  number = {15},
  journal = {Physical Review Letters},
  publisher = {American Physical Society (APS)},
  author = {Lachance-Quirion,  Dany and Lemonde,  Marc-Antoine and Simoneau,  Jean Olivier and St-Jean,  Lucas and Lemieux,  Pascal and Turcotte,  Sara and Wright,  Wyatt and Lacroix,  Amélie and Fréchette-Viens,  Joëlle and Shillito,  Ross and Hopfmueller,  Florian and Tremblay,  Maxime and Frattini,  Nicholas E. and Camirand Lemyre,  Julien and St-Jean,  Philippe},
  year = {2024},
  month = Apr 
}

@article{Stace2009,
  title = {Thresholds for Topological Codes in the Presence of Loss},
  author = {Stace, Thomas M. and Barrett, Sean D. and Doherty, Andrew C.},
  journal = {Phys. Rev. Lett.},
  volume = {102},
  issue = {20},
  pages = {200501},
  numpages = {4},
  year = {2009},
  month = {May},
  publisher = {American Physical Society},
  doi = {10.1103/PhysRevLett.102.200501},
  url = {https://link.aps.org/doi/10.1103/PhysRevLett.102.200501}
}

@article{Barrett2010,
  title = {Fault Tolerant Quantum Computation with Very High Threshold for Loss Errors},
  author = {Barrett, Sean D. and Stace, Thomas M.},
  journal = {Phys. Rev. Lett.},
  volume = {105},
  issue = {20},
  pages = {200502},
  numpages = {4},
  year = {2010},
  month = {Nov},
  publisher = {American Physical Society},
  doi = {10.1103/PhysRevLett.105.200502},
  url = {https://link.aps.org/doi/10.1103/PhysRevLett.105.200502}
}

@article{Zhang2026,
  title = {Logical qubits with erasure conversion using metastable neutral atoms},
  volume = {22},
  ISSN = {1745-2481},
  url = {http://dx.doi.org/10.1038/s41567-026-03309-0},
  DOI = {10.1038/s41567-026-03309-0},
  number = {6},
  journal = {Nature Physics},
  publisher = {Springer Science and Business Media LLC},
  author = {Zhang,  Bichen and Liu,  Genyue and Bornet,  Guillaume and Horvath,  Sebastian P. and Peng,  Pai and Ma,  Shuo and Huang,  Shilin and Puri,  Shruti and Thompson,  Jeff D.},
  year = {2026},
  month = Jun,
  pages = {910–916}
}

@misc{Pavlovich2026,
  doi = {10.48550/ARXIV.2607.29443},
  url = {https://arxiv.org/abs/2607.29443},
  author = {Pavlovich,  Margaret and Rojkov,  Ivan and Wang,  Chen and Puri,  Shruti},
  title = {Erasure surface code circuit without mid-circuit erasure checks},
  publisher = {arXiv},
  year = {2026},
  copyright = {arXiv.org perpetual,  non-exclusive license}
}

@article{gottesman2014fault,
  title={Fault-tolerant quantum computation with constant overhead},
  author={Gottesman, Daniel},
  journal={Quantum Information \& Computation},
  volume={14},
  number={15-16},
  pages={1338--1372},
  year={2014},
  publisher={Rinton Press, Incorporated, Paramus, NJ}
}

@article{Bravyi2024,
  title = {High-threshold and low-overhead fault-tolerant quantum memory},
  volume = {627},
  ISSN = {1476-4687},
  url = {http://dx.doi.org/10.1038/s41586-024-07107-7},
  DOI = {10.1038/s41586-024-07107-7},
  number = {8005},
  journal = {Nature},
  publisher = {Springer Science and Business Media LLC},
  author = {Bravyi,  Sergey and Cross,  Andrew W. and Gambetta,  Jay M. and Maslov,  Dmitri and Rall,  Patrick and Yoder,  Theodore J.},
  year = {2024},
  month = Mar,
  pages = {778–782}
}

@article{Xu2024,
  title = {Constant-overhead fault-tolerant quantum computation with reconfigurable atom arrays},
  volume = {20},
  ISSN = {1745-2481},
  url = {http://dx.doi.org/10.1038/s41567-024-02479-z},
  DOI = {10.1038/s41567-024-02479-z},
  number = {7},
  journal = {Nature Physics},
  publisher = {Springer Science and Business Media LLC},
  author = {Xu,  Qian and Bonilla Ataides,  J. Pablo and Pattison,  Christopher A. and Raveendran,  Nithin and Bluvstein,  Dolev and Wurtz,  Jonathan and Vasić,  Bane and Lukin,  Mikhail D. and Jiang,  Liang and Zhou,  Hengyun},
  year = {2024},
  month = Apr,
  pages = {1084–1090}
}

@article{Teoh2023,
  title = {Dual-rail encoding with superconducting cavities},
  volume = {120},
  ISSN = {1091-6490},
  url = {http://dx.doi.org/10.1073/pnas.2221736120},
  DOI = {10.1073/pnas.2221736120},
  number = {41},
  journal = {Proceedings of the National Academy of Sciences},
  publisher = {National Academy of Sciences},
  author = {Teoh,  James D. and Winkel,  Patrick and Babla,  Harshvardhan K. and Chapman,  Benjamin J. and Claes,  Jahan and de Graaf,  Stijn J. and Garmon,  John W. O. and Kalfus,  William D. and Lu,  Yao and Maiti,  Aniket and Sahay,  Kaavya and Thakur,  Neel and Tsunoda,  Takahiro and Xue,  Sophia H. and Frunzio,  Luigi and Girvin,  Steven M. and Puri,  Shruti and Schoelkopf,  Robert J.},
  year = {2023},
  month = Oct 
}

@article{Seis2023,
  title = {Improving trapped-ion-qubit memories via code-mediated error-channel balancing},
  volume = {107},
  ISSN = {2469-9934},
  url = {http://dx.doi.org/10.1103/PhysRevA.107.052417},
  DOI = {10.1103/physreva.107.052417},
  number = {5},
  journal = {Physical Review A},
  publisher = {American Physical Society (APS)},
  author = {Seis,  Yannick and Brown,  Benjamin J. and Sørensen,  Anders S. and Goodwin,  Joseph F.},
  year = {2023},
  month = May 
}

@article{vanRiggelen2022,
  title = {Phase flip code with semiconductor spin qubits},
  volume = {8},
  ISSN = {2056-6387},
  url = {http://dx.doi.org/10.1038/s41534-022-00639-8},
  DOI = {10.1038/s41534-022-00639-8},
  number = {1},
  journal = {npj Quantum Information},
  publisher = {Springer Science and Business Media LLC},
  author = {van Riggelen,  F. and Lawrie,  W. I. L. and Russ,  M. and Hendrickx,  N. W. and Sammak,  A. and Rispler,  M. and Terhal,  B. M. and Scappucci,  G. and Veldhorst,  M.},
  year = {2022},
  month = Oct 
}

@article{Kruckenhauser2025,
  title = {Dark Spin-Cat States as Biased Qubits},
  volume = {135},
  ISSN = {1079-7114},
  url = {http://dx.doi.org/10.1103/w9zh-jwsx},
  DOI = {10.1103/w9zh-jwsx},
  number = {2},
  journal = {Physical Review Letters},
  publisher = {American Physical Society (APS)},
  author = {Kruckenhauser,  Andreas and Yuan,  Ming and Zheng,  Han and Mamaev,  Mikhail and Zeng,  Pei and Mao,  Xuanhui and Xu,  Qian and Zache,  Torsten V. and Jiang,  Liang and van Bijnen,  Rick and Zoller,  Peter},
  year = {2025},
  month = Jul 
}

@misc{Brudney2026,
  doi = {10.48550/ARXIV.2608.13181},
  url = {https://arxiv.org/abs/2608.13181},
  author = {Brudney,  Sean and Burns,  Connor and Gregory,  Gabriel J. and Ritchie,  Evan and Wineland,  David J. and Allcock,  David T. C. and O'Reilly,  Jameson},
  title = {Mid-circuit ground-state cooling and ancilla readout in the $\textit{omg}$ architecture},
  publisher = {arXiv},
  year = {2026},
  copyright = {Creative Commons Attribution 4.0 International}
}

@article{Gu2025,
  title = {Optimizing Quantum Error-Correction Protocols with Erasure Qubits},
  volume = {6},
  ISSN = {2691-3399},
  url = {http://dx.doi.org/10.1103/985g-58gd},
  DOI = {10.1103/985g-58gd},
  number = {4},
  journal = {PRX Quantum},
  publisher = {American Physical Society (APS)},
  author = {Gu,  Shouzhen and Vaknin,  Yotam and Retzker,  Alex and Kubica,  Aleksander},
  year = {2025},
  month = Dec 
}

@article{Kolhatkar2026,
  title = {Efficient optical configurations for trapped-ion entangling gates},
  volume = {113},
  ISSN = {2469-9934},
  url = {http://dx.doi.org/10.1103/ly5s-tjk2},
  DOI = {10.1103/ly5s-tjk2},
  number = {4},
  journal = {Physical Review A},
  publisher = {American Physical Society (APS)},
  author = {Kolhatkar,  Aditya Milind and Mehta,  Karan K.},
  year = {2026},
  month = Apr 
}

@article{Ransford2026,
  title = {A 98-qubit trapped-ion quantum computer with all-to-all connectivity},
  volume = {655},
  ISSN = {1476-4687},
  url = {http://dx.doi.org/10.1038/s41586-026-10676-4},
  DOI = {10.1038/s41586-026-10676-4},
  number = {8121},
  journal = {Nature},
  publisher = {Springer Science and Business Media LLC},
  author = {Ransford,  Anthony and Allman,  M. S. and Arkinstall,  Jake and Campora,  J. P. and Cooper,  Samuel F. and Delaney,  Robert D. and Dreiling,  Joan M. and Estey,  Brian and Figgatt,  Caroline and Hall,  Alex and Husain,  Ali A. and Isanaka,  Akhil and Kennedy,  Colin J. and Kotibhaskar,  Nikhil and Madjarov,  Ivaylo S. and Mayer,  Karl and Milne,  Alistair R. and Park,  Annie J. and Reed,  Adam P. and Ancona,  Riley and Andersen,  Molly P. and Andres-Martinez,  Pablo and Angenent,  Will and Argueta,  Liz and Arkin,  Benjamin and Ascarrunz,  Leonardo and Baker,  William and Barnes,  Corey and Bartolotta,  John and Berg,  Jordan and Besand,  Ryan and Bjork,  Bryce and Blain,  Matt and Blanchard,  Paul and Blume-Kohout,  Robin and Bohn,  Matt and Borgna,  Agustín and Botamanenko,  Daniel Y. and Boutelle,  Robert and Brown,  Natalie and Buckingham,  Grant T. and Burdick,  Nathaniel Q. and Burton,  William Cody and Carey,  Varis and Carron,  Christopher J. and Chambers,  Joe and Chan,  Jia Wen and Children,  John and Colussi,  Victor E. and Crepinsek,  Steven and Cureton,  Andrew and Davies,  Joe and Davis,  Daniel and DeCross,  Matthew and Deen,  David and Delaney,  Conor and DelVento,  Davide and DeSalvo,  B. J. and Dominy,  Jason and Drotar,  Sydney and Duncan,  Ross and Eccles,  Vanya and Edgington,  Alec and Erickson,  Neal and Erickson,  Stephen and Ertsgaard,  Christopher T. and Esposito,  Jay and Evans,  Bruce and Evans,  Tyler and Fabrikant,  Maya I. and Fischer,  Andrew and Foltz,  Cameron and Foss-Feig,  Michael and Francois,  David and Freyberg,  Brad and Gao,  Charles and Garay,  Robert and Garvin,  Jane and Gaudiosi,  David M. and Gilbreth,  Christopher N. and Giles,  Josh and Glynn,  Erin and Graves,  Jeff and Hansen,  Azure and Hayes,  David and Heidemann,  Lukas and Higashi,  Bob and Hilbun,  Tyler and Hines,  Jordan and Hlavaty,  Ariana and Hoffman,  Kyle and Hoffman,  Ian M. and Holliman,  Craig and Hooper,  Isobel and Horning,  Bob and Hostetter,  James and Hothem,  Daniel and Houlton,  Jack and Hout,  Jared and Hutson,  Ross and Jacobs,  Ryan T. and Jacobs,  Trent and Johannsen,  Melf and Johansen,  Jacob and Jones,  Loren and Julian,  Sydney and Jung,  Ryan and Keay,  Aidan and Klein,  Todd and Koch,  Mark and Kondo,  Ryo and Kong,  Chang and Kosto,  Asa and Lawrence,  Alan and Liefer,  David and Lollie,  Michelle and Lucchetti,  Dominic and Lysne,  Nathan K. and Lytle,  Christian and MacPherson,  Callum and Malm,  Andrew and Mather,  Spencer and Mathewson,  Brian and Maxwell,  Daniel and McCaffrey,  Lauren and McDougall,  Hannah and Mendoza,  Robin and Miller,  David B. and Mills,  Michael and Morrison,  Richard and Narmour,  Louis and Nguyen,  Nhung and Nugent,  Lora and Olson,  Scott and Ouellette,  Daniel and Parks,  Jeremy and Peters,  Zach and Peterson,  Timothy A. and Petricka,  Jessie and Pino,  Juan M. and Polito,  Frank and Potter,  Andrew C. and Preidl,  Matthias and Price,  Gabriel and Proctor,  Timothy and Pugh,  McKinley and Ratcliff,  Noah and Raymondson,  Daisy and Rhodes,  Peter and Roman,  Conrad and Roy,  Craig and Ryan-Anderson,  Ciaran and Sanchez,  Fernando Betanzo and Sangiolo,  George and Sawadski,  Tatiana and Schaffer,  Andrew and Schow,  Peter and Sedlacek,  Jon and Semenenko,  Henry and Shevchuk,  Peter and Shore,  Susan and Siegfried,  Peter and Singhal,  Kartik and Sivarajah,  Seyon and Skripka,  Thomas and Sletten,  Lucas and Spaun,  Ben and Sprenkle,  R. Tucker and Stoufer,  Paul and Tader,  Mariel and Taylor,  Stephen F. and Thompson,  Travis H. and Tobey,  Raanan and Tran,  Anh and Tran,  Tam and Vittorini,  Grahame and Volin,  Curtis and Walker,  Jim and White,  Sam and Williams,  Garrett R. and Wilson,  Douglas and Wolf,  Quinn and Wringe,  Chester and Young,  Kevin and Zheng,  Jian and Zuraski,  Kristen and Baldwin,  Charles H. and Chernoguzov,  Alex and Gaebler,  John P. and Sanders,  Steven J. and Neyenhuis,  Brian and Stutz,  Russell and Bohnet,  Justin G.},
  year = {2026},
  month = Jun,
  pages = {81–86}
}

@article{Lim2023,
  title = {Fault-tolerant qubit encoding using a spin-7/2 qudit},
  volume = {108},
  ISSN = {2469-9934},
  url = {http://dx.doi.org/10.1103/PhysRevA.108.062403},
  DOI = {10.1103/physreva.108.062403},
  number = {6},
  journal = {Physical Review A},
  publisher = {American Physical Society (APS)},
  author = {Lim,  Sumin and Liu,  Junjie and Ardavan,  Arzhang},
  year = {2023},
  month = Dec 
}

@article{Shi2026,
  title = {Efficient implementation of a quantum algorithm with a trapped ion qudit},
  volume = {17},
  ISSN = {2041-1723},
  url = {http://dx.doi.org/10.1038/s41467-026-68746-0},
  DOI = {10.1038/s41467-026-68746-0},
  number = {1},
  journal = {Nature Communications},
  publisher = {Springer Science and Business Media LLC},
  author = {Shi,  Xiaoyang and Sinanan-Singh,  Jasmine and Burke,  Timothy J. and Chiaverini,  John and Chuang,  Isaac L.},
  year = {2026},
  month = Jan 
}

@article{Low2026,
  title = {Quantum logic operations and algorithms in a single 25-level atomic qudit},
  volume = {17},
  ISSN = {2041-1723},
  url = {http://dx.doi.org/10.1038/s41467-026-72662-8},
  DOI = {10.1038/s41467-026-72662-8},
  number = {1},
  journal = {Nature Communications},
  publisher = {Springer Science and Business Media LLC},
  author = {Low,  Pei Jiang and Zutt,  Nicholas C. F. and Tathed,  Gaurav A. and Senko,  Crystal},
  year = {2026},
  month = Jun 
}

@article{Larson1986,
  title = {Sympathetic cooling of trapped ions: A laser-cooled two-species nonneutral ion plasma},
  author = {Larson, D. J. and Bergquist, J. C. and Bollinger, J. J. and Itano, Wayne M. and Wineland, D. J.},
  journal = {Phys. Rev. Lett.},
  volume = {57},
  issue = {1},
  pages = {70--73},
  numpages = {0},
  year = {1986},
  month = {Jul},
  publisher = {American Physical Society},
  doi = {10.1103/PhysRevLett.57.70},
  url = {https://link.aps.org/doi/10.1103/PhysRevLett.57.70}
}

@article{Chen2017,
  title = {Sympathetic Ground State Cooling and Time-Dilation Shifts in an ${^{27}\mathrm{Al}}^{+}$ Optical Clock},
  author = {Chen, J.-S. and Brewer, S. M. and Chou, C. W. and Wineland, D. J. and Leibrandt, D. R. and Hume, D. B.},
  journal = {Phys. Rev. Lett.},
  volume = {118},
  issue = {5},
  pages = {053002},
  numpages = {5},
  year = {2017},
  month = {Jan},
  publisher = {American Physical Society},
  doi = {10.1103/PhysRevLett.118.053002},
  url = {https://link.aps.org/doi/10.1103/PhysRevLett.118.053002}
}

@article{Morigi2000,
  title = {Ground State Laser Cooling Using Electromagnetically Induced Transparency},
  volume = {85},
  ISSN = {1079-7114},
  url = {http://dx.doi.org/10.1103/PhysRevLett.85.4458},
  DOI = {10.1103/physrevlett.85.4458},
  number = {21},
  journal = {Physical Review Letters},
  publisher = {American Physical Society (APS)},
  author = {Morigi,  Giovanna and Eschner,  J\"{u}rgen and Keitel,  Christoph H.},
  year = {2000},
  month = Nov,
  pages = {4458–4461}
}

\appendix

\section{Erasure conversion efficacy}
\label{sec:erasure}

The $D_{5/2}$ manifold in singly-ionized calcium has a lifetime of 1.168(7)\,s~\cite{Barton2000} and only decays to the $S_{1/2}$ or $D_{3/2}$ manifolds, which are both detected during an FC. This converts all natural decays during an experiment into erasure errors without disturbing coherence of the $D_{5/2}$ manifold~\cite{shi2025long}, although our 500\,\textmu s FC induces an additional leakage probability of $0.0428(2)\%$. If we assume that the decay probability is approximately constant during the FC, then $75\%$ of these events should happen early enough to be detected and converted to erasure errors, leaving undetected leakage induced by the FC in just $0.0107(1)\%$ of cases. 

When we perform an FC immediately after heralding preparation of the $\ket{\uparrow}_{5/2}\equiv\ket{D_{5/2},m_J=+5/2}$ state~\cite{sotirova2024high}, we find the `dark' photon counts distribution in~\ref{fig:erasureHisto}(c) and a `dark' detection probability of $99.936(8)\%$. This implies that our false-positive erasure rate is less than $0.064(8)\%$ since the contribution from decay during the preparation FC is a true erasure error. The main contributor to false positive events is decay during the leakage check FC, which is a check-induced erasure error. The only clear physical mechanism for flagging an erasure when no leakage occurred is excessive background photon counts, which have a probability of just $\sim5\times10^{-10}$ to cross the count threshold based on a Poissonian fit to the dark histogram with average photon number $\lambda=0.5626(3)$.

On the other hand, when the $S_{1/2}$ or $D_{3/2}$ manifolds are populated, which here we ensure by applying a near-resonant 854\,nm laser beam to depopulate the $D_{5/2}$ manifold and performing a preliminary FC, we obtain the `bright' histogram in~\ref{fig:erasureHisto}(c) with $\lambda=40.18(4)$ and detect a bright ion $99.963(6)\%$ of the time. Poissonian statistics contribute only $\sim3\times10^{-9}$ to the infidelity for these parameters, so we attribute most of the false-negative events to a combination of background gas collisions and 393\,nm laser leakage that repopulates the $D_{5/2}$ manifold via excitation to the $P_{3/2}$ manifold. This represents our leakage-to-erasure conversion efficiency for leakage into the $S_{1/2}$ or $D_{3/2}$ manifolds. 

For the spin-5/2 cat encoding, we employ the sequence in Fig.~\ref{fig:coherent_erasure} to erasure-convert leakage in the non-qubit $D_{5/2}$ sublevels. We first (i) apply just the 397\,nm laser beam for 20\,\textmu s to pump the coolant ion into the metastable $D_{3/2}$ manifold, where it will not respond to subsequent 729\,nm laser pulses. Then (ii), we drive $\pi$ pulses on the 729\,nm $\ket{\uparrow}_{3/2}\leftrightarrow\ket{\uparrow}_S$ and $\ket{\downarrow}_{3/2}\leftrightarrow\ket{\downarrow}_S$ transitions, (iii) pump all $S_{1/2}$ population to $D_{3/2}$ again, and finally (iv) drive $\pi$ pulses on the 729\,nm $\ket{\uparrow}_{1/2}\leftrightarrow\ket{\downarrow}_S$ and $\ket{\downarrow}_{1/2}\leftrightarrow\ket{\uparrow}_S$ transitions. To improve upon the bare fidelity of our 729\,nm $\pi$-pulses, we repeat the whole sequence a second time, resulting in an average erasure conversion efficiency for the four intermediate states of $0.9963(3)$. When we prepare $\ket{\uparrow}_{5/2}$, the erasure probability is $0.0077(9)$ and the post-selected (meaning non-erasure) $\ket{\uparrow}_{5/2}$ population is $0.9911(9)$, which is consistent with the base SPAM fidelity for this state. The erasure rate is significantly higher than the floor given by decay during the FC, implying that there is some off-resonant driving down to the $S_{1/2}$ manifold during the erasure conversion pulses. This effect is even stronger for $\ket{\downarrow}_{5/2}\equiv\ket{D_{5/2},m_J=-5/2}$, which has an erasure probability of $0.0138(12)$ and a post-selected population of $0.9959(6)$.

Our false-positive and false-negative erasure detection rates are competitive with the best demonstrations in dual-rail superconducting~\cite{koottandavida2024erasure,levine2024demonstrating,hung2026fast} and neutral atom~\cite{ma2023high} systems, which is important for fully harnessing the logical-level benefits of the erasure bias we explore in the following sections~\cite{chang2025surface}. Notably, this is achieved using the exact same hardware and beam parameters as state readout, which is already an essential primitive of every atom-based quantum computer, sensor, and simulator. Thus, metastable trapped-ion qubits support fast, high-fidelity erasure checks with zero experimental overhead besides the time taken for the FC, which can be shortened significantly using known techniques~\cite{myerson2008high,crain2019high}. Our check-induced error is currently much higher than in these systems because our FC time is longer than the spin-5/2 qubit coherence, but this can be addressed with well-understood experimental upgrades~\cite{coherenceImprovement}. 

\end{document}